\pdfoutput=1
\documentclass[letterpaper,twocolumn,10pt]{article}
\usepackage{usenix2019_v3}
\usepackage{amsmath,booktabs,graphicx,helvet,tikz}
\usetikzlibrary{arrows.meta}
\hypersetup{pdfauthor={Yangyang Qian, Xiaoyue Chen, Bin Li, Lingda Meng, Can Li},
  pdftitle={From Completions to Concurrency: Rethinking Host I/O for High-Bandwidth Flash},
  colorlinks=true,linkcolor=black,citecolor=black,urlcolor=black}
\definecolor{rawblue}{HTML}{3878AE}
\definecolor{graybar}{HTML}{D4D8DB}
\definecolor{stagemint}{HTML}{95C9AF}
\definecolor{tinyorange}{HTML}{F0A04B}
\definecolor{deeporange}{HTML}{BD5513}
\newcommand{\chartfont}{\sffamily\fontsize{8.4}{9.3}\selectfont}
\newcommand{\paperauthor}[3]{%
  \makebox[.31\textwidth]{\begin{tabular}[t]{@{}c@{}}
    {\upshape #1}\\[-1pt]
    {\normalsize\itshape #2}\\[-2pt]
    {\small\ttfamily\upshape #3}
  \end{tabular}}}
\newcommand{\email}[1]{\href{mailto:#1}{#1}}
\newcommand{\authorblock}{%
  \paperauthor{Yangyang Qian}{Southeast University}{\email{220214893@aa.seu.edu.cn}}%
  \paperauthor{Xiaoyue Chen}{Jinan University}{\email{cxy0123@stu2024.jnu.edu.cn}}\\[10pt]
  \paperauthor{Bin Li}{Southeast University}{\email{libin@seu.edu.cn}}%
  \paperauthor{Lingda Meng}{Beihang University}{\email{mengld@buaa.edu.cn}}%
  \paperauthor{Can Li}{Peking University}{\email{ss\_leechan@pku.edu.cn}}}
\newcommand{\Motivation}{%
\begin{tikzpicture}[x=1bp,y=1bp,every node/.style={font=\chartfont,inner sep=0pt,outer sep=0pt}]
\node[anchor=east] at (24,21) {0};
\draw[black,line width=.45pt] (26,21)--(28,21);
\draw[black!23,line width=.32pt] (28,36.333)--(110,36.333);
\node[anchor=east] at (24,36.333) {50};
\draw[black,line width=.45pt] (26,36.333)--(28,36.333);
\draw[black!23,line width=.32pt] (28,51.667)--(110,51.667);
\node[anchor=east] at (24,51.667) {100};
\draw[black,line width=.45pt] (26,51.667)--(28,51.667);
\draw[black!23,line width=.32pt] (28,67)--(110,67);
\node[anchor=east] at (24,67) {150};
\draw[black,line width=.45pt] (26,67)--(28,67);
\draw[black!23,line width=.32pt] (28,82.333)--(110,82.333);
\node[anchor=east] at (24,82.333) {200};
\draw[black,line width=.45pt] (26,82.333)--(28,82.333);
\draw[black,line width=.45pt] (28,21)--(110,21);
\draw[black,line width=.45pt] (28,21)--(28,90);
\node[rotate=90] at (4,55.5) {M renewals/s};
\node[] at (69,99) {(a) CPU replay};
\path[fill=rawblue,draw=black!82,line width=.4pt] (39,21) rectangle ++(22,53.955);
\node[fill=white] at (50,80.355) {175.94};
\node[] at (50,14) {8};
\path[fill=tinyorange,draw=black!82,line width=.4pt] (77,21) rectangle ++(22,57.024);
\node[fill=white] at (88,83.424) {185.95};
\node[] at (88,14) {128};
\draw[black!80,dash pattern=on 2.4pt off 1.5pt,line width=.6pt] (28,57.417)--(110,57.417);
\node[anchor=east] at (144,21) {0};
\draw[black,line width=.45pt] (146,21)--(148,21);
\draw[black!23,line width=.32pt] (148,38.25)--(230,38.25);
\node[anchor=east] at (144,38.25) {150};
\draw[black,line width=.45pt] (146,38.25)--(148,38.25);
\draw[black!23,line width=.32pt] (148,55.5)--(230,55.5);
\node[anchor=east] at (144,55.5) {300};
\draw[black,line width=.45pt] (146,55.5)--(148,55.5);
\draw[black!23,line width=.32pt] (148,72.75)--(230,72.75);
\node[anchor=east] at (144,72.75) {450};
\draw[black,line width=.45pt] (146,72.75)--(148,72.75);
\draw[black!23,line width=.32pt] (148,90)--(230,90);
\node[anchor=east] at (144,90) {600};
\draw[black,line width=.45pt] (146,90)--(148,90);
\draw[black,line width=.45pt] (148,21)--(230,21);
\draw[black,line width=.45pt] (148,21)--(148,90);
\node[rotate=90] at (124,55.5) {GB/s};
\node[] at (189,99) {(b) Modeled BW};
\path[fill=rawblue,draw=black!82,line width=.4pt] (159,21) rectangle ++(22,57.41);
\node[fill=white] at (170,83.81) {499.22};
\node[] at (170,14) {8};
\path[fill=tinyorange,draw=black!82,line width=.4pt] (197,21) rectangle ++(22,42.078);
\node[fill=white] at (208,68.478) {365.90};
\node[] at (208,14) {128};
\draw[black!80,dash pattern=on 2.4pt off 1.5pt,line width=.6pt] (148,76.936)--(230,76.936);
\node[] at (120,2) {Refill threshold $G$ (pages)};
\end{tikzpicture}%
}
\newcommand{\TracePlot}{%
\begin{tikzpicture}[x=1bp,y=1bp,every node/.style={font=\chartfont,inner sep=0pt,outer sep=0pt}]
\node[anchor=east] at (27,22) {0};
\draw[black,line width=.45pt] (29,22)--(31,22);
\draw[black!23,line width=.32pt] (31,39.92)--(234,39.92);
\node[anchor=east] at (27,39.92) {256};
\draw[black,line width=.45pt] (29,39.92)--(31,39.92);
\draw[black!23,line width=.32pt] (31,57.84)--(234,57.84);
\node[anchor=east] at (27,57.84) {512};
\draw[black,line width=.45pt] (29,57.84)--(31,57.84);
\draw[black!23,line width=.32pt] (31,75.76)--(234,75.76);
\node[anchor=east] at (27,75.76) {768};
\draw[black,line width=.45pt] (29,75.76)--(31,75.76);
\draw[black!23,line width=.32pt] (31,93.68)--(234,93.68);
\node[anchor=east] at (27,93.68) {1024};
\draw[black,line width=.45pt] (29,93.68)--(31,93.68);
\draw[black,line width=.45pt] (31,22)--(234,22);
\draw[black,line width=.45pt] (31,22)--(31,99);
\node[rotate=90] at (4,60.5) {In-flight pages};
\draw[black,line width=.45pt] (31,22)--(31,20);
\node[] at (31,15) {0};
\draw[black,line width=.45pt] (81.75,22)--(81.75,20);
\node[] at (81.75,15) {100};
\draw[black,line width=.45pt] (132.5,22)--(132.5,20);
\node[] at (132.5,15) {200};
\draw[black,line width=.45pt] (183.25,22)--(183.25,20);
\node[] at (183.25,15) {300};
\draw[black,line width=.45pt] (234,22)--(234,20);
\node[] at (234,15) {400};
\node[] at (132.5,3) {Elapsed time ($\mu$s)};
\draw[rawblue,line width=1.05pt] (32,108)--(45,108);
\node[anchor=west] at (49,108) {8 pages};
\draw[rawblue,line width=1.05pt] plot coordinates {(32.015,92.295) (34.045,84.947) (36.075,89.807) (38.105,91.178) (40.135,91.16) (42.165,91.164) (44.195,91.172) (46.225,91.155) (48.255,91.174) (50.285,91.167) (52.315,91.152) (54.345,91.182) (56.375,91.161) (58.405,91.165) (60.435,91.175) (62.465,91.152) (64.495,91.176) (66.525,91.167) (68.555,91.154) (70.585,91.179) (72.615,91.16) (74.645,91.163) (76.675,91.173) (78.705,91.154) (80.735,91.174) (82.765,91.168) (84.795,91.151) (86.825,91.18) (88.855,91.159) (90.885,91.163) (92.915,91.173) (94.945,91.155) (96.975,91.174) (99.005,91.166) (101.035,91.154) (103.065,91.18) (105.095,91.161) (107.125,91.165) (109.155,91.173) (111.185,91.154) (113.215,91.174) (115.245,91.168) (117.275,91.153) (119.305,91.181) (121.335,91.161) (123.365,91.164) (125.395,91.173) (127.425,91.155) (129.455,91.174) (131.485,91.167) (133.515,91.152) (135.545,91.181) (137.575,91.161) (139.605,91.164) (141.635,91.173) (143.665,91.152) (145.695,91.174) (147.725,91.167) (149.755,91.153) (151.785,91.18) (153.815,91.163) (155.845,91.155) (157.875,89.977) (159.905,80.512) (161.935,56.529) (163.965,28.246) (165.995,22.438) (168.025,22.046) (170.055,22) (172.085,22) (174.115,22) (176.145,22) (178.175,22) (180.205,22) (182.235,22) (184.265,22) (186.295,22) (188.325,22) (190.355,22) (192.385,22) (194.415,22) (196.445,22) (198.475,22) (200.505,22) (202.535,22) (204.565,22) (206.595,22) (208.625,22) (210.655,22) (212.685,22) (214.715,22) (216.745,22) (218.775,22) (220.805,22) (222.835,22) (224.865,22) (226.895,22) (228.925,22) (230.955,22) (232.985,22)};
\draw[black!75,densely dotted,line width=.6pt] (167.444,23)--(167.444,91);
\node[anchor=west] at (171.444,91) {268.9 $\mu$s};
\draw[deeporange,line width=1.05pt,dash pattern=on 4pt off 1.45pt] (99,108)--(112,108);
\node[anchor=west] at (116,108) {128 pages};
\draw[deeporange,line width=1.05pt,dash pattern=on 4pt off 1.45pt] plot coordinates {(32.015,90.786) (34.045,50.536) (36.075,56.812) (38.105,50.971) (40.135,45.693) (42.165,49.607) (44.195,53.118) (46.225,47.276) (48.255,49.868) (50.285,49.363) (52.315,51.106) (54.345,49.864) (56.375,48.35) (58.405,49.55) (60.435,51.64) (62.465,49.333) (64.495,46.792) (66.525,52.342) (68.555,50.874) (70.585,47.588) (72.615,49.339) (74.645,52.082) (76.675,48.849) (78.705,48.082) (80.735,50.455) (82.765,51.129) (84.795,49.606) (86.825,47.62) (88.855,51.569) (90.885,51.357) (92.915,47.869) (94.945,49.159) (96.975,52.765) (99.005,49.239) (101.035,47.748) (103.065,51.145) (105.095,50.754) (107.125,48.063) (109.155,49.127) (111.185,51.827) (113.215,49.735) (115.245,49.057) (117.275,49.388) (119.305,50.492) (121.335,50.567) (123.365,48.711) (125.395,49.425) (127.425,51.469) (129.455,49.317) (131.485,48.32) (133.515,51.23) (135.545,50.631) (137.575,48.161) (139.605,49.443) (141.635,51.376) (143.665,49.095) (145.695,48.491) (147.725,50.775) (149.755,50.079) (151.785,49.603) (153.815,49.076) (155.845,49.614) (157.875,51.106) (159.905,49.014) (161.935,48.682) (163.965,51.15) (165.995,50.236) (168.025,47.952) (170.055,50.323) (172.085,50.714) (174.115,48.971) (176.145,49.476) (178.175,50.696) (180.205,49.563) (182.235,49.218) (184.265,50.352) (186.295,49.715) (188.325,49.811) (190.355,50.145) (192.385,49.166) (194.415,50.14) (196.445,50.562) (198.475,48.84) (200.505,49.504) (202.535,48.156) (204.565,45.143) (206.595,44.33) (208.625,40.234) (210.655,34.446) (212.685,33.094) (214.715,31.919) (216.745,29.436) (218.775,28.73) (220.805,26.906) (222.835,24.153) (224.865,23.083) (226.895,22.064) (228.925,22) (230.955,22) (232.985,22)};
\draw[black!75,densely dotted,line width=.6pt] (222.614,23)--(222.614,73);
\node[anchor=east] at (218.614,73) {377.6 $\mu$s};
\draw[black!75,densely dotted,line width=.6pt] (174,108)--(187,108);
\node[anchor=west] at (191,108) {Mean finish};
\end{tikzpicture}%
}
\newcommand{\Occupancy}{%
\begin{tikzpicture}[x=1bp,y=1bp,every node/.style={font=\chartfont,inner sep=0pt,outer sep=0pt}]
\path[fill=rawblue,draw=black!82,line width=.4pt] (5,105) rectangle ++(10,6);
\node[anchor=west] at (18,108) {In flight};
\path[fill=tinyorange,draw=black!82,line width=.4pt] (66,105) rectangle ++(10,6);
\node[anchor=west] at (79,108) {Gather};
\path[fill=stagemint,draw=black!82,line width=.4pt] (123,105) rectangle ++(10,6);
\node[anchor=west] at (136,108) {Service};
\path[fill=graybar,draw=black!82,line width=.4pt] (185,105) rectangle ++(10,6);
\node[anchor=west] at (198,108) {Idle};
\node[anchor=east] at (25,61) {8};
\path[fill=rawblue,draw=black!82,line width=.4pt] (30,53) rectangle ++(181.941,16);
\node[white] at (120.97,61) {946};
\path[fill=tinyorange,draw=black!82,line width=.4pt] (211.941,53) rectangle ++(2.659,16);
\draw[black,line width=.45pt] (213.27,69)--(213.27,72);
\draw[black,line width=.45pt] (213.27,72)--(182,72);
\draw[black,line width=.45pt] (182,72)--(182,84);
\node[] at (182,90) {14};
\path[fill=stagemint,draw=black!82,line width=.4pt] (214.6,53) rectangle ++(4.408,16);
\draw[black,line width=.45pt] (216.804,69)--(216.804,75);
\draw[black,line width=.45pt] (216.804,75)--(206,75);
\draw[black,line width=.45pt] (206,75)--(206,84);
\node[] at (206,90) {23};
\path[fill=graybar,draw=black!82,line width=.4pt] (219.007,53) rectangle ++(7.993,16);
\draw[black,line width=.45pt] (223.004,69)--(223.004,78);
\draw[black,line width=.45pt] (223.004,78)--(230,78);
\draw[black,line width=.45pt] (230,78)--(230,84);
\node[] at (230,90) {42};
\node[anchor=east] at (25,32) {128};
\path[fill=rawblue,draw=black!82,line width=.4pt] (30,24) rectangle ++(73.558,16);
\node[white] at (66.779,32) {382};
\path[fill=tinyorange,draw=black!82,line width=.4pt] (103.558,24) rectangle ++(68.617,16);
\node[black] at (137.866,32) {357};
\path[fill=stagemint,draw=black!82,line width=.4pt] (172.175,24) rectangle ++(46.806,16);
\node[black] at (195.578,32) {243};
\path[fill=graybar,draw=black!82,line width=.4pt] (218.981,24) rectangle ++(8.019,16);
\node[anchor=west] at (230,32) {42};
\draw[black,line width=.45pt] (30,24)--(30,21);
\node[] at (30,15) {0};
\draw[black,line width=.45pt] (79.25,24)--(79.25,21);
\node[] at (79.25,15) {256};
\draw[black,line width=.45pt] (128.5,24)--(128.5,21);
\node[] at (128.5,15) {512};
\draw[black,line width=.45pt] (177.75,24)--(177.75,21);
\node[] at (177.75,15) {768};
\draw[black,line width=.45pt] (227,24)--(227,21);
\node[] at (227,15) {1024};
\node[rotate=90] at (4,46) {Threshold $G$};
\node[] at (128.5,3) {Mean slots (labels rounded independently)};
\end{tikzpicture}%
}
\newcommand{\LatencyPlot}{%
\begin{tikzpicture}[x=1bp,y=1bp,every node/.style={font=\chartfont,inner sep=0pt,outer sep=0pt}]
\path[fill=graybar,draw=black!82,line width=.4pt] (7,113) rectangle ++(10,6);
\node[anchor=west] at (20,116) {Immediate};
\path[fill=rawblue,draw=black!82,line width=.4pt] (74,113) rectangle ++(10,6);
\node[anchor=west] at (87,116) {Raw};
\path[fill=stagemint,draw=black!82,line width=.4pt] (115,113) rectangle ++(10,6);
\node[anchor=west] at (128,116) {Two-pass};
\path[fill=tinyorange,draw=black!82,line width=.4pt] (180,113) rectangle ++(10,6);
\node[anchor=west] at (193,116) {RefillIO};
\node[anchor=east] at (25,24) {0};
\draw[black,line width=.45pt] (27,24)--(29,24);
\draw[black!23,line width=.32pt] (29,39.327)--(234,39.327);
\node[anchor=east] at (25,39.327) {100};
\draw[black,line width=.45pt] (27,39.327)--(29,39.327);
\draw[black!23,line width=.32pt] (29,54.654)--(234,54.654);
\node[anchor=east] at (25,54.654) {200};
\draw[black,line width=.45pt] (27,54.654)--(29,54.654);
\draw[black!23,line width=.32pt] (29,69.981)--(234,69.981);
\node[anchor=east] at (25,69.981) {300};
\draw[black,line width=.45pt] (27,69.981)--(29,69.981);
\draw[black!23,line width=.32pt] (29,85.308)--(234,85.308);
\node[anchor=east] at (25,85.308) {400};
\draw[black,line width=.45pt] (27,85.308)--(29,85.308);
\draw[black!23,line width=.32pt] (29,100.636)--(234,100.636);
\node[anchor=east] at (25,100.636) {500};
\draw[black,line width=.45pt] (27,100.636)--(29,100.636);
\draw[black,line width=.45pt] (29,24)--(234,24);
\draw[black,line width=.45pt] (29,24)--(29,106);
\node[rotate=90] at (4,65) {GB/s};
\node[] at (63.167,17) {20};
\path[fill=graybar,draw=black!82,line width=.4pt] (38.867,24) rectangle ++(11.4,15.542);
\draw[line width=.45pt] (44.567,39.199)--(44.567,39.784);
\draw[line width=.32pt] (41.967,39.199)--(47.167,39.199);
\draw[line width=.32pt] (41.967,39.784)--(47.167,39.784);
\node[rotate=90,anchor=west,fill=white,inner sep=.6bp] at (44.567,42.784) {100\%};
\path[fill=rawblue,draw=black!82,line width=.4pt] (51.267,24) rectangle ++(11.4,15.282);
\draw[line width=.45pt] (56.967,38.802)--(56.967,39.679);
\draw[line width=.32pt] (54.367,38.802)--(59.567,38.802);
\draw[line width=.32pt] (54.367,39.679)--(59.567,39.679);
\node[rotate=90,anchor=west,fill=white,inner sep=.6bp] at (56.967,42.679) {98.33\%};
\path[fill=stagemint,draw=black!82,line width=.4pt] (63.667,24) rectangle ++(11.4,15.397);
\draw[line width=.45pt] (69.367,38.855)--(69.367,39.757);
\draw[line width=.32pt] (66.767,38.855)--(71.967,38.855);
\draw[line width=.32pt] (66.767,39.757)--(71.967,39.757);
\node[rotate=90,anchor=west,fill=white,inner sep=.6bp] at (69.367,42.757) {99.06\%};
\path[fill=tinyorange,draw=black!82,line width=.4pt] (76.067,24) rectangle ++(11.4,15.403);
\draw[line width=.45pt] (81.767,38.875)--(81.767,39.763);
\draw[line width=.32pt] (79.167,38.875)--(84.367,38.875);
\draw[line width=.32pt] (79.167,39.763)--(84.367,39.763);
\node[rotate=90,anchor=west,fill=white,inner sep=.6bp] at (81.767,42.763) {99.11\%};
\node[fill=white,inner sep=.8bp] at (63.167,81) {of Immediate};
\node[] at (131.5,17) {4};
\path[fill=graybar,draw=black!82,line width=.4pt] (107.2,24) rectangle ++(11.4,69.132);
\draw[line width=.45pt] (112.9,91.884)--(112.9,94.783);
\draw[line width=.32pt] (110.3,91.884)--(115.5,91.884);
\draw[line width=.32pt] (110.3,94.783)--(115.5,94.783);
\path[fill=rawblue,draw=black!82,line width=.4pt] (119.6,24) rectangle ++(11.4,27.171);
\draw[line width=.45pt] (125.3,50.072)--(125.3,52.314);
\draw[line width=.32pt] (122.7,50.072)--(127.9,50.072);
\draw[line width=.32pt] (122.7,52.314)--(127.9,52.314);
\path[fill=stagemint,draw=black!82,line width=.4pt] (132,24) rectangle ++(11.4,68.379);
\draw[line width=.45pt] (137.7,89.837)--(137.7,94.528);
\draw[line width=.32pt] (135.1,89.837)--(140.3,89.837);
\draw[line width=.32pt] (135.1,94.528)--(140.3,94.528);
\path[fill=tinyorange,draw=black!82,line width=.4pt] (144.4,24) rectangle ++(11.4,69.003);
\draw[line width=.45pt] (150.1,91.604)--(150.1,94.576);
\draw[line width=.32pt] (147.5,91.604)--(152.7,91.604);
\draw[line width=.32pt] (147.5,94.576)--(152.7,94.576);
\node[] at (199.833,17) {2.5};
\path[fill=graybar,draw=black!82,line width=.4pt] (175.533,24) rectangle ++(11.4,75.497);
\draw[line width=.45pt] (181.233,97.367)--(181.233,100.47);
\draw[line width=.32pt] (178.633,97.367)--(183.833,97.367);
\draw[line width=.32pt] (178.633,100.47)--(183.833,100.47);
\path[fill=rawblue,draw=black!82,line width=.4pt] (187.933,24) rectangle ++(11.4,27.273);
\draw[line width=.45pt] (193.633,50.166)--(193.633,52.424);
\draw[line width=.32pt] (191.033,50.166)--(196.233,50.166);
\draw[line width=.32pt] (191.033,52.424)--(196.233,52.424);
\path[fill=stagemint,draw=black!82,line width=.4pt] (200.333,24) rectangle ++(11.4,74.666);
\draw[line width=.45pt] (206.033,96.042)--(206.033,100.076);
\draw[line width=.32pt] (203.433,96.042)--(208.633,96.042);
\draw[line width=.32pt] (203.433,100.076)--(208.633,100.076);
\path[fill=tinyorange,draw=black!82,line width=.4pt] (212.733,24) rectangle ++(11.4,75.291);
\draw[line width=.45pt] (218.433,97.025)--(218.433,100.102);
\draw[line width=.32pt] (215.833,97.025)--(221.033,97.025);
\draw[line width=.32pt] (215.833,100.102)--(221.033,100.102);
\node[] at (131.5,3) {Page latency ($\mu$s)};
\end{tikzpicture}%
}
\newcommand{\GridPlot}{%
\begin{tikzpicture}[x=1bp,y=1bp,every node/.style={font=\chartfont,inner sep=0pt,outer sep=0pt}]
\path[fill=graybar,draw=black!82,line width=.4pt] (39,123) rectangle ++(10,6);
\node[anchor=west] at (52,126) {SPDK NS};
\path[fill=rawblue,draw=black!82,line width=.4pt] (107,123) rectangle ++(10,6);
\node[anchor=west] at (120,126) {SPDK Raw};
\path[fill=white,draw=black!82,line width=.4pt] (182,123) rectangle ++(10,6);
\node[anchor=west] at (195,126) {Fixed slot};
\path[fill=stagemint,draw=black!82,line width=.4pt] (254,123) rectangle ++(10,6);
\draw[black!72,line width=.36pt] (260,123)--(264,127);
\draw[black!72,line width=.36pt] (256,123)--(262,129);
\draw[black!72,line width=.36pt] (254,125)--(258,129);
\node[anchor=west] at (267,126) {Two-pass};
\path[fill=tinyorange,draw=black!82,line width=.4pt] (327,123) rectangle ++(10,6);
\node[anchor=west] at (340,126) {RefillIO};
\draw[black!80,dash pattern=on 2.4pt off 1.5pt,line width=.6pt] (399,126)--(413,126);
\node[anchor=west] at (418,126) {Target};
\node[anchor=east] at (25,27) {0};
\draw[black,line width=.45pt] (27,27)--(29,27);
\draw[black!23,line width=.32pt] (29,45.889)--(239,45.889);
\node[anchor=east] at (25,45.889) {50};
\draw[black,line width=.45pt] (27,45.889)--(29,45.889);
\draw[black!23,line width=.32pt] (29,64.778)--(239,64.778);
\node[anchor=east] at (25,64.778) {100};
\draw[black,line width=.45pt] (27,64.778)--(29,64.778);
\draw[black!23,line width=.32pt] (29,83.667)--(239,83.667);
\node[anchor=east] at (25,83.667) {150};
\draw[black,line width=.45pt] (27,83.667)--(29,83.667);
\draw[black!23,line width=.32pt] (29,102.556)--(239,102.556);
\node[anchor=east] at (25,102.556) {200};
\draw[black,line width=.45pt] (27,102.556)--(29,102.556);
\draw[black,line width=.45pt] (29,27)--(239,27);
\draw[black,line width=.45pt] (29,27)--(29,112);
\node[rotate=90] at (4,69.5) {M renewals/s};
\node[] at (55.25,20) {8};
\path[fill=graybar,draw=black!82,line width=.4pt] (33.65,27) rectangle ++(8,13.633);
\draw[black,line width=.45pt] (37.65,39.499)--(37.65,42.042);
\draw[black,line width=.55pt] (35.65,39.499)--(39.65,39.499);
\draw[black,line width=.55pt] (35.65,42.042)--(39.65,42.042);
\path[fill=rawblue,draw=black!82,line width=.4pt] (42.45,27) rectangle ++(8,16.501);
\draw[black,line width=.45pt] (46.45,42.8)--(46.45,44.255);
\draw[black,line width=.55pt] (44.45,42.8)--(48.45,42.8);
\draw[black,line width=.55pt] (44.45,44.255)--(48.45,44.255);
\path[fill=white,draw=black!82,line width=.4pt] (51.25,27) rectangle ++(8,50.252);
\draw[black,line width=.45pt] (55.25,74.48)--(55.25,80.725);
\draw[black,line width=.55pt] (53.25,74.48)--(57.25,74.48);
\draw[black,line width=.55pt] (53.25,80.725)--(57.25,80.725);
\path[fill=stagemint,draw=black!82,line width=.4pt] (60.05,27) rectangle ++(8,52.754);
\draw[black!72,line width=.36pt] (64.05,27)--(68.05,31);
\draw[black!72,line width=.36pt] (60.05,27)--(68.05,35);
\draw[black!72,line width=.36pt] (60.05,31)--(68.05,39);
\draw[black!72,line width=.36pt] (60.05,35)--(68.05,43);
\draw[black!72,line width=.36pt] (60.05,39)--(68.05,47);
\draw[black!72,line width=.36pt] (60.05,43)--(68.05,51);
\draw[black!72,line width=.36pt] (60.05,47)--(68.05,55);
\draw[black!72,line width=.36pt] (60.05,51)--(68.05,59);
\draw[black!72,line width=.36pt] (60.05,55)--(68.05,63);
\draw[black!72,line width=.36pt] (60.05,59)--(68.05,67);
\draw[black!72,line width=.36pt] (60.05,63)--(68.05,71);
\draw[black!72,line width=.36pt] (60.05,67)--(68.05,75);
\draw[black!72,line width=.36pt] (60.05,71)--(68.05,79);
\draw[black!72,line width=.36pt] (60.05,75)--(64.804,79.754);
\draw[black!72,line width=.36pt] (60.05,79)--(60.804,79.754);
\draw[black,line width=.45pt] (64.05,64.905)--(64.05,92.405);
\draw[black,line width=.55pt] (62.05,64.905)--(66.05,64.905);
\draw[black,line width=.55pt] (62.05,92.405)--(66.05,92.405);
\path[fill=tinyorange,draw=black!82,line width=.4pt] (68.85,27) rectangle ++(8,66.467);
\draw[black,line width=.45pt] (72.85,87.592)--(72.85,100.264);
\draw[black,line width=.55pt] (70.85,87.592)--(74.85,87.592);
\draw[black,line width=.55pt] (70.85,100.264)--(74.85,100.264);
\node[] at (107.75,20) {32};
\path[fill=graybar,draw=black!82,line width=.4pt] (86.15,27) rectangle ++(8,16.161);
\draw[black,line width=.45pt] (90.15,42.616)--(90.15,44.063);
\draw[black,line width=.55pt] (88.15,42.616)--(92.15,42.616);
\draw[black,line width=.55pt] (88.15,44.063)--(92.15,44.063);
\path[fill=rawblue,draw=black!82,line width=.4pt] (94.95,27) rectangle ++(8,18.343);
\draw[black,line width=.45pt] (98.95,44.365)--(98.95,46.536);
\draw[black,line width=.55pt] (96.95,44.365)--(100.95,44.365);
\draw[black,line width=.55pt] (96.95,46.536)--(100.95,46.536);
\path[fill=white,draw=black!82,line width=.4pt] (103.75,27) rectangle ++(8,49.273);
\draw[black,line width=.45pt] (107.75,68.809)--(107.75,84.221);
\draw[black,line width=.55pt] (105.75,68.809)--(109.75,68.809);
\draw[black,line width=.55pt] (105.75,84.221)--(109.75,84.221);
\path[fill=stagemint,draw=black!82,line width=.4pt] (112.55,27) rectangle ++(8,56.271);
\draw[black!72,line width=.36pt] (116.55,27)--(120.55,31);
\draw[black!72,line width=.36pt] (112.55,27)--(120.55,35);
\draw[black!72,line width=.36pt] (112.55,31)--(120.55,39);
\draw[black!72,line width=.36pt] (112.55,35)--(120.55,43);
\draw[black!72,line width=.36pt] (112.55,39)--(120.55,47);
\draw[black!72,line width=.36pt] (112.55,43)--(120.55,51);
\draw[black!72,line width=.36pt] (112.55,47)--(120.55,55);
\draw[black!72,line width=.36pt] (112.55,51)--(120.55,59);
\draw[black!72,line width=.36pt] (112.55,55)--(120.55,63);
\draw[black!72,line width=.36pt] (112.55,59)--(120.55,67);
\draw[black!72,line width=.36pt] (112.55,63)--(120.55,71);
\draw[black!72,line width=.36pt] (112.55,67)--(120.55,75);
\draw[black!72,line width=.36pt] (112.55,71)--(120.55,79);
\draw[black!72,line width=.36pt] (112.55,75)--(120.55,83);
\draw[black!72,line width=.36pt] (112.55,79)--(116.821,83.271);
\draw[black!72,line width=.36pt] (112.55,83)--(112.821,83.271);
\draw[black,line width=.45pt] (116.55,70.924)--(116.55,93.445);
\draw[black,line width=.55pt] (114.55,70.924)--(118.55,70.924);
\draw[black,line width=.55pt] (114.55,93.445)--(118.55,93.445);
\path[fill=tinyorange,draw=black!82,line width=.4pt] (121.35,27) rectangle ++(8,68.608);
\draw[black,line width=.45pt] (125.35,83.578)--(125.35,103.758);
\draw[black,line width=.55pt] (123.35,83.578)--(127.35,83.578);
\draw[black,line width=.55pt] (123.35,103.758)--(127.35,103.758);
\node[] at (160.25,20) {64};
\path[fill=graybar,draw=black!82,line width=.4pt] (138.65,27) rectangle ++(8,16.65);
\draw[black,line width=.45pt] (142.65,41.378)--(142.65,44.604);
\draw[black,line width=.55pt] (140.65,41.378)--(144.65,41.378);
\draw[black,line width=.55pt] (140.65,44.604)--(144.65,44.604);
\path[fill=rawblue,draw=black!82,line width=.4pt] (147.45,27) rectangle ++(8,19.19);
\draw[black,line width=.45pt] (151.45,44.635)--(151.45,47.077);
\draw[black,line width=.55pt] (149.45,44.635)--(153.45,44.635);
\draw[black,line width=.55pt] (149.45,47.077)--(153.45,47.077);
\path[fill=white,draw=black!82,line width=.4pt] (156.25,27) rectangle ++(8,47.481);
\draw[black,line width=.45pt] (160.25,64.689)--(160.25,84.393);
\draw[black,line width=.55pt] (158.25,64.689)--(162.25,64.689);
\draw[black,line width=.55pt] (158.25,84.393)--(162.25,84.393);
\path[fill=stagemint,draw=black!82,line width=.4pt] (165.05,27) rectangle ++(8,58.999);
\draw[black!72,line width=.36pt] (169.05,27)--(173.05,31);
\draw[black!72,line width=.36pt] (165.05,27)--(173.05,35);
\draw[black!72,line width=.36pt] (165.05,31)--(173.05,39);
\draw[black!72,line width=.36pt] (165.05,35)--(173.05,43);
\draw[black!72,line width=.36pt] (165.05,39)--(173.05,47);
\draw[black!72,line width=.36pt] (165.05,43)--(173.05,51);
\draw[black!72,line width=.36pt] (165.05,47)--(173.05,55);
\draw[black!72,line width=.36pt] (165.05,51)--(173.05,59);
\draw[black!72,line width=.36pt] (165.05,55)--(173.05,63);
\draw[black!72,line width=.36pt] (165.05,59)--(173.05,67);
\draw[black!72,line width=.36pt] (165.05,63)--(173.05,71);
\draw[black!72,line width=.36pt] (165.05,67)--(173.05,75);
\draw[black!72,line width=.36pt] (165.05,71)--(173.05,79);
\draw[black!72,line width=.36pt] (165.05,75)--(173.05,83);
\draw[black!72,line width=.36pt] (165.05,79)--(172.049,85.999);
\draw[black!72,line width=.36pt] (165.05,83)--(168.049,85.999);
\draw[black,line width=.45pt] (169.05,78.597)--(169.05,93.308);
\draw[black,line width=.55pt] (167.05,78.597)--(171.05,78.597);
\draw[black,line width=.55pt] (167.05,93.308)--(171.05,93.308);
\path[fill=tinyorange,draw=black!82,line width=.4pt] (173.85,27) rectangle ++(8,67.073);
\draw[black,line width=.45pt] (177.85,70.673)--(177.85,105.096);
\draw[black,line width=.55pt] (175.85,70.673)--(179.85,70.673);
\draw[black,line width=.55pt] (175.85,105.096)--(179.85,105.096);
\node[] at (212.75,20) {128};
\path[fill=graybar,draw=black!82,line width=.4pt] (191.15,27) rectangle ++(8,16.118);
\draw[black,line width=.45pt] (195.15,40.988)--(195.15,44.951);
\draw[black,line width=.55pt] (193.15,40.988)--(197.15,40.988);
\draw[black,line width=.55pt] (193.15,44.951)--(197.15,44.951);
\path[fill=rawblue,draw=black!82,line width=.4pt] (199.95,27) rectangle ++(8,18.835);
\draw[black,line width=.45pt] (203.95,43.706)--(203.95,47.4);
\draw[black,line width=.55pt] (201.95,43.706)--(205.95,43.706);
\draw[black,line width=.55pt] (201.95,47.4)--(205.95,47.4);
\path[fill=white,draw=black!82,line width=.4pt] (208.75,27) rectangle ++(8,47.163);
\draw[black,line width=.45pt] (212.75,67.599)--(212.75,84.65);
\draw[black,line width=.55pt] (210.75,67.599)--(214.75,67.599);
\draw[black,line width=.55pt] (210.75,84.65)--(214.75,84.65);
\path[fill=stagemint,draw=black!82,line width=.4pt] (217.55,27) rectangle ++(8,54.969);
\draw[black!72,line width=.36pt] (221.55,27)--(225.55,31);
\draw[black!72,line width=.36pt] (217.55,27)--(225.55,35);
\draw[black!72,line width=.36pt] (217.55,31)--(225.55,39);
\draw[black!72,line width=.36pt] (217.55,35)--(225.55,43);
\draw[black!72,line width=.36pt] (217.55,39)--(225.55,47);
\draw[black!72,line width=.36pt] (217.55,43)--(225.55,51);
\draw[black!72,line width=.36pt] (217.55,47)--(225.55,55);
\draw[black!72,line width=.36pt] (217.55,51)--(225.55,59);
\draw[black!72,line width=.36pt] (217.55,55)--(225.55,63);
\draw[black!72,line width=.36pt] (217.55,59)--(225.55,67);
\draw[black!72,line width=.36pt] (217.55,63)--(225.55,71);
\draw[black!72,line width=.36pt] (217.55,67)--(225.55,75);
\draw[black!72,line width=.36pt] (217.55,71)--(225.55,79);
\draw[black!72,line width=.36pt] (217.55,75)--(224.519,81.969);
\draw[black!72,line width=.36pt] (217.55,79)--(220.519,81.969);
\draw[black,line width=.45pt] (221.55,74.866)--(221.55,92.755);
\draw[black,line width=.55pt] (219.55,74.866)--(223.55,74.866);
\draw[black,line width=.55pt] (219.55,92.755)--(223.55,92.755);
\path[fill=tinyorange,draw=black!82,line width=.4pt] (226.35,27) rectangle ++(8,70.247);
\draw[black,line width=.45pt] (230.35,79.725)--(230.35,103.537);
\draw[black,line width=.55pt] (228.35,79.725)--(232.35,79.725);
\draw[black,line width=.55pt] (228.35,103.537)--(232.35,103.537);
\draw[black!80,dash pattern=on 2.4pt off 1.5pt,line width=.6pt] (29,71.861)--(239,71.861);
\node[] at (134,5) {(a) Measured renewal rate vs. batch size (pages)};
\node[anchor=east] at (280,27) {0};
\draw[black,line width=.45pt] (282,27)--(284,27);
\draw[black!23,line width=.32pt] (284,42.179)--(494,42.179);
\node[anchor=east] at (280,42.179) {100};
\draw[black,line width=.45pt] (282,42.179)--(284,42.179);
\draw[black!23,line width=.32pt] (284,57.357)--(494,57.357);
\node[anchor=east] at (280,57.357) {200};
\draw[black,line width=.45pt] (282,57.357)--(284,57.357);
\draw[black!23,line width=.32pt] (284,72.536)--(494,72.536);
\node[anchor=east] at (280,72.536) {300};
\draw[black,line width=.45pt] (282,72.536)--(284,72.536);
\draw[black!23,line width=.32pt] (284,87.714)--(494,87.714);
\node[anchor=east] at (280,87.714) {400};
\draw[black,line width=.45pt] (282,87.714)--(284,87.714);
\draw[black!23,line width=.32pt] (284,102.893)--(494,102.893);
\node[anchor=east] at (280,102.893) {500};
\draw[black,line width=.45pt] (282,102.893)--(284,102.893);
\draw[black,line width=.45pt] (284,27)--(494,27);
\draw[black,line width=.45pt] (284,27)--(284,112);
\node[rotate=90] at (259,69.5) {GB/s};
\node[] at (310.25,20) {8};
\path[fill=graybar,draw=black!82,line width=.4pt] (288.65,27) rectangle ++(8,22.407);
\draw[black,line width=.45pt] (292.65,47.597)--(292.65,51.656);
\draw[black,line width=.55pt] (290.65,47.597)--(294.65,47.597);
\draw[black,line width=.55pt] (290.65,51.656)--(294.65,51.656);
\path[fill=rawblue,draw=black!82,line width=.4pt] (297.45,27) rectangle ++(8,27.115);
\draw[black,line width=.45pt] (301.45,53.01)--(301.45,55.264);
\draw[black,line width=.55pt] (299.45,53.01)--(303.45,53.01);
\draw[black,line width=.55pt] (299.45,55.264)--(303.45,55.264);
\path[fill=white,draw=black!82,line width=.4pt] (306.25,27) rectangle ++(8,75.92);
\draw[black,line width=.45pt] (310.25,101.938)--(310.25,103.778);
\draw[black,line width=.55pt] (308.25,101.938)--(312.25,101.938);
\draw[black,line width=.55pt] (308.25,103.778)--(312.25,103.778);
\path[fill=stagemint,draw=black!82,line width=.4pt] (315.05,27) rectangle ++(8,73.955);
\draw[black!72,line width=.36pt] (319.05,27)--(323.05,31);
\draw[black!72,line width=.36pt] (315.05,27)--(323.05,35);
\draw[black!72,line width=.36pt] (315.05,31)--(323.05,39);
\draw[black!72,line width=.36pt] (315.05,35)--(323.05,43);
\draw[black!72,line width=.36pt] (315.05,39)--(323.05,47);
\draw[black!72,line width=.36pt] (315.05,43)--(323.05,51);
\draw[black!72,line width=.36pt] (315.05,47)--(323.05,55);
\draw[black!72,line width=.36pt] (315.05,51)--(323.05,59);
\draw[black!72,line width=.36pt] (315.05,55)--(323.05,63);
\draw[black!72,line width=.36pt] (315.05,59)--(323.05,67);
\draw[black!72,line width=.36pt] (315.05,63)--(323.05,71);
\draw[black!72,line width=.36pt] (315.05,67)--(323.05,75);
\draw[black!72,line width=.36pt] (315.05,71)--(323.05,79);
\draw[black!72,line width=.36pt] (315.05,75)--(323.05,83);
\draw[black!72,line width=.36pt] (315.05,79)--(323.05,87);
\draw[black!72,line width=.36pt] (315.05,83)--(323.05,91);
\draw[black!72,line width=.36pt] (315.05,87)--(323.05,95);
\draw[black!72,line width=.36pt] (315.05,91)--(323.05,99);
\draw[black!72,line width=.36pt] (315.05,95)--(321.005,100.955);
\draw[black!72,line width=.36pt] (315.05,99)--(317.005,100.955);
\draw[black,line width=.45pt] (319.05,93.12)--(319.05,103.731);
\draw[black,line width=.55pt] (317.05,93.12)--(321.05,93.12);
\draw[black,line width=.55pt] (317.05,103.731)--(321.05,103.731);
\path[fill=tinyorange,draw=black!82,line width=.4pt] (323.85,27) rectangle ++(8,75.775);
\draw[black,line width=.45pt] (327.85,101.874)--(327.85,103.65);
\draw[black,line width=.55pt] (325.85,101.874)--(329.85,101.874);
\draw[black,line width=.55pt] (325.85,103.65)--(329.85,103.65);
\node[] at (362.75,20) {32};
\path[fill=graybar,draw=black!82,line width=.4pt] (341.15,27) rectangle ++(8,26.528);
\draw[black,line width=.45pt] (345.15,52.599)--(345.15,54.955);
\draw[black,line width=.55pt] (343.15,52.599)--(347.15,52.599);
\draw[black,line width=.55pt] (343.15,54.955)--(347.15,54.955);
\path[fill=rawblue,draw=black!82,line width=.4pt] (349.95,27) rectangle ++(8,30.128);
\draw[black,line width=.45pt] (353.95,55.608)--(353.95,58.989);
\draw[black,line width=.55pt] (351.95,55.608)--(355.95,55.608);
\draw[black,line width=.55pt] (351.95,58.989)--(355.95,58.989);
\path[fill=white,draw=black!82,line width=.4pt] (358.75,27) rectangle ++(8,73.384);
\draw[black,line width=.45pt] (362.75,95.156)--(362.75,103.742);
\draw[black,line width=.55pt] (360.75,95.156)--(364.75,95.156);
\draw[black,line width=.55pt] (360.75,103.742)--(364.75,103.742);
\path[fill=stagemint,draw=black!82,line width=.4pt] (367.55,27) rectangle ++(8,75.031);
\draw[black!72,line width=.36pt] (371.55,27)--(375.55,31);
\draw[black!72,line width=.36pt] (367.55,27)--(375.55,35);
\draw[black!72,line width=.36pt] (367.55,31)--(375.55,39);
\draw[black!72,line width=.36pt] (367.55,35)--(375.55,43);
\draw[black!72,line width=.36pt] (367.55,39)--(375.55,47);
\draw[black!72,line width=.36pt] (367.55,43)--(375.55,51);
\draw[black!72,line width=.36pt] (367.55,47)--(375.55,55);
\draw[black!72,line width=.36pt] (367.55,51)--(375.55,59);
\draw[black!72,line width=.36pt] (367.55,55)--(375.55,63);
\draw[black!72,line width=.36pt] (367.55,59)--(375.55,67);
\draw[black!72,line width=.36pt] (367.55,63)--(375.55,71);
\draw[black!72,line width=.36pt] (367.55,67)--(375.55,75);
\draw[black!72,line width=.36pt] (367.55,71)--(375.55,79);
\draw[black!72,line width=.36pt] (367.55,75)--(375.55,83);
\draw[black!72,line width=.36pt] (367.55,79)--(375.55,87);
\draw[black!72,line width=.36pt] (367.55,83)--(375.55,91);
\draw[black!72,line width=.36pt] (367.55,87)--(375.55,95);
\draw[black!72,line width=.36pt] (367.55,91)--(375.55,99);
\draw[black!72,line width=.36pt] (367.55,95)--(374.581,102.031);
\draw[black!72,line width=.36pt] (367.55,99)--(370.581,102.031);
\draw[black,line width=.45pt] (371.55,98.456)--(371.55,103.728);
\draw[black,line width=.55pt] (369.55,98.456)--(373.55,98.456);
\draw[black,line width=.55pt] (369.55,103.728)--(373.55,103.728);
\path[fill=tinyorange,draw=black!82,line width=.4pt] (376.35,27) rectangle ++(8,75.851);
\draw[black,line width=.45pt] (380.35,101.045)--(380.35,103.578);
\draw[black,line width=.55pt] (378.35,101.045)--(382.35,101.045);
\draw[black,line width=.55pt] (378.35,103.578)--(382.35,103.578);
\node[] at (415.25,20) {64};
\path[fill=graybar,draw=black!82,line width=.4pt] (393.65,27) rectangle ++(8,27.313);
\draw[black,line width=.45pt] (397.65,50.562)--(397.65,55.818);
\draw[black,line width=.55pt] (395.65,50.562)--(399.65,50.562);
\draw[black,line width=.55pt] (395.65,55.818)--(399.65,55.818);
\path[fill=rawblue,draw=black!82,line width=.4pt] (402.45,27) rectangle ++(8,31.418);
\draw[black,line width=.45pt] (406.45,55.917)--(406.45,59.844);
\draw[black,line width=.55pt] (404.45,55.917)--(408.45,55.917);
\draw[black,line width=.55pt] (404.45,59.844)--(408.45,59.844);
\path[fill=white,draw=black!82,line width=.4pt] (411.25,27) rectangle ++(8,72.201);
\draw[black,line width=.45pt] (415.25,89.943)--(415.25,103.295);
\draw[black,line width=.55pt] (413.25,89.943)--(417.25,89.943);
\draw[black,line width=.55pt] (413.25,103.295)--(417.25,103.295);
\path[fill=stagemint,draw=black!82,line width=.4pt] (420.05,27) rectangle ++(8,75.026);
\draw[black!72,line width=.36pt] (424.05,27)--(428.05,31);
\draw[black!72,line width=.36pt] (420.05,27)--(428.05,35);
\draw[black!72,line width=.36pt] (420.05,31)--(428.05,39);
\draw[black!72,line width=.36pt] (420.05,35)--(428.05,43);
\draw[black!72,line width=.36pt] (420.05,39)--(428.05,47);
\draw[black!72,line width=.36pt] (420.05,43)--(428.05,51);
\draw[black!72,line width=.36pt] (420.05,47)--(428.05,55);
\draw[black!72,line width=.36pt] (420.05,51)--(428.05,59);
\draw[black!72,line width=.36pt] (420.05,55)--(428.05,63);
\draw[black!72,line width=.36pt] (420.05,59)--(428.05,67);
\draw[black!72,line width=.36pt] (420.05,63)--(428.05,71);
\draw[black!72,line width=.36pt] (420.05,67)--(428.05,75);
\draw[black!72,line width=.36pt] (420.05,71)--(428.05,79);
\draw[black!72,line width=.36pt] (420.05,75)--(428.05,83);
\draw[black!72,line width=.36pt] (420.05,79)--(428.05,87);
\draw[black!72,line width=.36pt] (420.05,83)--(428.05,91);
\draw[black!72,line width=.36pt] (420.05,87)--(428.05,95);
\draw[black!72,line width=.36pt] (420.05,91)--(428.05,99);
\draw[black!72,line width=.36pt] (420.05,95)--(427.076,102.026);
\draw[black!72,line width=.36pt] (420.05,99)--(423.076,102.026);
\draw[black,line width=.45pt] (424.05,100.332)--(424.05,103.278);
\draw[black,line width=.55pt] (422.05,100.332)--(426.05,100.332);
\draw[black,line width=.55pt] (422.05,103.278)--(426.05,103.278);
\path[fill=tinyorange,draw=black!82,line width=.4pt] (428.85,27) rectangle ++(8,75.318);
\draw[black,line width=.45pt] (432.85,100.918)--(432.85,103.267);
\draw[black,line width=.55pt] (430.85,100.918)--(434.85,100.918);
\draw[black,line width=.55pt] (430.85,103.267)--(434.85,103.267);
\node[] at (467.75,20) {128};
\path[fill=graybar,draw=black!82,line width=.4pt] (446.15,27) rectangle ++(8,26.218);
\draw[black,line width=.45pt] (450.15,49.954)--(450.15,55.792);
\draw[black,line width=.55pt] (448.15,49.954)--(452.15,49.954);
\draw[black,line width=.55pt] (448.15,55.792)--(452.15,55.792);
\path[fill=rawblue,draw=black!82,line width=.4pt] (454.95,27) rectangle ++(8,30.216);
\draw[black,line width=.45pt] (458.95,56.321)--(458.95,58.582);
\draw[black,line width=.55pt] (456.95,56.321)--(460.95,56.321);
\draw[black,line width=.55pt] (456.95,58.582)--(460.95,58.582);
\path[fill=white,draw=black!82,line width=.4pt] (463.75,27) rectangle ++(8,47.625);
\draw[black,line width=.45pt] (467.75,72.503)--(467.75,77.903);
\draw[black,line width=.55pt] (465.75,72.503)--(469.75,72.503);
\draw[black,line width=.55pt] (465.75,77.903)--(469.75,77.903);
\path[fill=stagemint,draw=black!82,line width=.4pt] (472.55,27) rectangle ++(8,50.337);
\draw[black!72,line width=.36pt] (476.55,27)--(480.55,31);
\draw[black!72,line width=.36pt] (472.55,27)--(480.55,35);
\draw[black!72,line width=.36pt] (472.55,31)--(480.55,39);
\draw[black!72,line width=.36pt] (472.55,35)--(480.55,43);
\draw[black!72,line width=.36pt] (472.55,39)--(480.55,47);
\draw[black!72,line width=.36pt] (472.55,43)--(480.55,51);
\draw[black!72,line width=.36pt] (472.55,47)--(480.55,55);
\draw[black!72,line width=.36pt] (472.55,51)--(480.55,59);
\draw[black!72,line width=.36pt] (472.55,55)--(480.55,63);
\draw[black!72,line width=.36pt] (472.55,59)--(480.55,67);
\draw[black!72,line width=.36pt] (472.55,63)--(480.55,71);
\draw[black!72,line width=.36pt] (472.55,67)--(480.55,75);
\draw[black!72,line width=.36pt] (472.55,71)--(478.887,77.337);
\draw[black!72,line width=.36pt] (472.55,75)--(474.887,77.337);
\draw[black,line width=.45pt] (476.55,74.795)--(476.55,81.117);
\draw[black,line width=.55pt] (474.55,74.795)--(478.55,74.795);
\draw[black,line width=.55pt] (474.55,81.117)--(478.55,81.117);
\path[fill=tinyorange,draw=black!82,line width=.4pt] (481.35,27) rectangle ++(8,55.538);
\draw[black,line width=.45pt] (485.35,76.408)--(485.35,84.396);
\draw[black,line width=.55pt] (483.35,76.408)--(487.35,76.408);
\draw[black,line width=.55pt] (483.35,84.396)--(487.35,84.396);
\draw[black!80,dash pattern=on 2.4pt off 1.5pt,line width=.6pt] (284,100.829)--(494,100.829);
\node[] at (389,5) {(b) Modeled bandwidth vs. refill threshold (pages)};
\end{tikzpicture}%
}
\newcommand{\SelectedRows}{%
SPDK NS & 128 & 42.66 & 172.73 & 180.9 & 0/6\\
SPDK Raw & 128 & 49.86 & 199.07 & 208.5 & 0/6\\
Fixed slot & 32 & 130.43 & 483.47 & 722.4 & 4/6\\
Two-pass & 32 & 148.95 & 494.32 & 804.0 & 5/6\\
RefillIO & 64 & 177.55 & 496.21 & 703.9 & 6/6\\%
}
\newcommand{\StepRows}{%
SPDK NS & 45.44 & 42.28--47.09 & 0/6\\
SPDK Raw & 50.81 & 48.60--52.99 & 0/6\\
Fixed slot & 131.28 & 109.94--153.09 & 4/6\\
Two-pass & 156.35 & 130.22--176.80 & 6/6\\
RefillIO & 173.05 & 135.42--202.79 & 6/6\\%
}
\newcommand{\GateRows}{%
Fixed & 8 & 945.7 & 13.8 & 499.22 & 6/6\\
Fixed & 128 & 382.3 & 356.7 & 355.48 & 0/6\\
Zero & 8 & 968.6 & 13.8 & 499.61 & 6/6\\
Zero & 128 & 739.3 & 251.0 & 495.69 & 6/6\\%
}
\newcommand{\CostRows}{%
0 & 493.0 & 494.4 & 494.4 & 494.4 & 1.0\\
100 & 449.8 & 495.3 & 495.3 & 495.3 & 9.6\\
250 & 297.2 & 497.6 & 499.2 & 497.3 & 23.6\\
500 & 189.6 & 412.8 & 500.1 & 500.1 & 46.3\\%
}
\newcommand{\SurfacePlot}{%
\begin{tikzpicture}[x=1bp,y=1bp,every node/.style={font=\chartfont,inner sep=0pt,outer sep=0pt}]
\node[] at (92,103) {(a) Wait for 8};
\node[] at (41,22) {1,024};
\node[anchor=east] at (20,87) {2.5};
\path[fill=rawblue!88!black,draw=black!82,line width=.4pt] (24,79) rectangle ++(34,16);
\node[white] at (41,87) {493.3};
\node[anchor=east] at (20,71) {4};
\path[fill=rawblue!30,draw=black!82,line width=.4pt] (24,63) rectangle ++(34,16);
\node[black] at (41,71) {469.5};
\node[anchor=east] at (20,55) {10};
\path[fill=rawblue!13,draw=black!82,line width=.4pt] (24,47) rectangle ++(34,16);
\node[black] at (41,55) {212.6};
\node[anchor=east] at (20,39) {20};
\path[fill=rawblue!6,draw=black!82,line width=.4pt] (24,31) rectangle ++(34,16);
\node[black] at (41,39) {109.0};
\node[] at (75,22) {2,048};
\path[fill=rawblue!31,draw=black!82,line width=.4pt] (58,79) rectangle ++(34,16);
\node[black] at (75,87) {486.0};
\path[fill=rawblue!29,draw=black!82,line width=.4pt] (58,63) rectangle ++(34,16);
\node[black] at (75,71) {468.5};
\path[fill=rawblue!15,draw=black!82,line width=.4pt] (58,47) rectangle ++(34,16);
\node[black] at (75,55) {244.1};
\path[fill=rawblue!7,draw=black!82,line width=.4pt] (58,31) rectangle ++(34,16);
\node[black] at (75,39) {124.3};
\node[] at (109,22) {4,096};
\path[fill=rawblue!28,draw=black!82,line width=.4pt] (92,79) rectangle ++(34,16);
\node[black] at (109,87) {450.4};
\path[fill=rawblue!26,draw=black!82,line width=.4pt] (92,63) rectangle ++(34,16);
\node[black] at (109,71) {416.9};
\path[fill=rawblue!15,draw=black!82,line width=.4pt] (92,47) rectangle ++(34,16);
\node[black] at (109,55) {244.1};
\path[fill=rawblue!7,draw=black!82,line width=.4pt] (92,31) rectangle ++(34,16);
\node[black] at (109,39) {124.3};
\node[] at (143,22) {8,192};
\path[fill=rawblue!28,draw=black!82,line width=.4pt] (126,79) rectangle ++(34,16);
\node[black] at (143,87) {444.4};
\path[fill=rawblue!26,draw=black!82,line width=.4pt] (126,63) rectangle ++(34,16);
\node[black] at (143,71) {406.8};
\path[fill=rawblue!15,draw=black!82,line width=.4pt] (126,47) rectangle ++(34,16);
\node[black] at (143,55) {244.1};
\path[fill=rawblue!7,draw=black!82,line width=.4pt] (126,31) rectangle ++(34,16);
\node[black] at (143,39) {124.3};
\node[] at (255,103) {(b) Wait for 128};
\node[] at (204,22) {1,024};
\node[anchor=east] at (183,87) {2.5};
\path[fill=rawblue!22,draw=black!82,line width=.4pt] (187,79) rectangle ++(34,16);
\node[black] at (204,87) {351.8};
\node[anchor=east] at (183,71) {4};
\path[fill=rawblue!17,draw=black!82,line width=.4pt] (187,63) rectangle ++(34,16);
\node[black] at (204,71) {278.7};
\node[anchor=east] at (183,55) {10};
\path[fill=rawblue!9,draw=black!82,line width=.4pt] (187,47) rectangle ++(34,16);
\node[black] at (204,55) {148.7};
\node[anchor=east] at (183,39) {20};
\path[fill=rawblue!5,draw=black!82,line width=.4pt] (187,31) rectangle ++(34,16);
\node[black] at (204,39) {83.7};
\node[] at (238,22) {2,048};
\path[fill=rawblue!88!black,draw=black!82,line width=.4pt] (221,79) rectangle ++(34,16);
\node[white] at (238,87) {491.9};
\path[fill=rawblue!30,draw=black!82,line width=.4pt] (221,63) rectangle ++(34,16);
\node[black] at (238,71) {474.4};
\path[fill=rawblue!15,draw=black!82,line width=.4pt] (221,47) rectangle ++(34,16);
\node[black] at (238,55) {236.4};
\path[fill=rawblue!7,draw=black!82,line width=.4pt] (221,31) rectangle ++(34,16);
\node[black] at (238,39) {121.4};
\node[] at (272,22) {4,096};
\path[fill=rawblue!28,draw=black!82,line width=.4pt] (255,79) rectangle ++(34,16);
\node[black] at (272,87) {451.3};
\path[fill=rawblue!26,draw=black!82,line width=.4pt] (255,63) rectangle ++(34,16);
\node[black] at (272,71) {420.1};
\path[fill=rawblue!15,draw=black!82,line width=.4pt] (255,47) rectangle ++(34,16);
\node[black] at (272,55) {242.8};
\path[fill=rawblue!7,draw=black!82,line width=.4pt] (255,31) rectangle ++(34,16);
\node[black] at (272,39) {124.0};
\node[] at (306,22) {8,192};
\path[fill=rawblue!28,draw=black!82,line width=.4pt] (289,79) rectangle ++(34,16);
\node[black] at (306,87) {440.9};
\path[fill=rawblue!25,draw=black!82,line width=.4pt] (289,63) rectangle ++(34,16);
\node[black] at (306,71) {404.0};
\path[fill=rawblue!15,draw=black!82,line width=.4pt] (289,47) rectangle ++(34,16);
\node[black] at (306,55) {243.1};
\path[fill=rawblue!7,draw=black!82,line width=.4pt] (289,31) rectangle ++(34,16);
\node[black] at (306,39) {124.0};
\node[] at (418,103) {(c) Take up to 128};
\node[] at (367,22) {1,024};
\node[anchor=east] at (346,87) {2.5};
\path[fill=rawblue!88!black,draw=black!82,line width=.4pt] (350,79) rectangle ++(34,16);
\node[white] at (367,87) {494.4};
\node[anchor=east] at (346,71) {4};
\path[fill=rawblue!29,draw=black!82,line width=.4pt] (350,63) rectangle ++(34,16);
\node[black] at (367,71) {468.5};
\node[anchor=east] at (346,55) {10};
\path[fill=rawblue!13,draw=black!82,line width=.4pt] (350,47) rectangle ++(34,16);
\node[black] at (367,55) {214.2};
\node[anchor=east] at (346,39) {20};
\path[fill=rawblue!7,draw=black!82,line width=.4pt] (350,31) rectangle ++(34,16);
\node[black] at (367,39) {109.4};
\node[] at (401,22) {2,048};
\path[fill=rawblue!30,draw=black!82,line width=.4pt] (384,79) rectangle ++(34,16);
\node[black] at (401,87) {483.1};
\path[fill=rawblue!30,draw=black!82,line width=.4pt] (384,63) rectangle ++(34,16);
\node[black] at (401,71) {469.2};
\path[fill=rawblue!15,draw=black!82,line width=.4pt] (384,47) rectangle ++(34,16);
\node[black] at (401,55) {244.2};
\path[fill=rawblue!7,draw=black!82,line width=.4pt] (384,31) rectangle ++(34,16);
\node[black] at (401,39) {124.3};
\node[] at (435,22) {4,096};
\path[fill=rawblue!28,draw=black!82,line width=.4pt] (418,79) rectangle ++(34,16);
\node[black] at (435,87) {450.4};
\path[fill=rawblue!26,draw=black!82,line width=.4pt] (418,63) rectangle ++(34,16);
\node[black] at (435,71) {415.8};
\path[fill=rawblue!15,draw=black!82,line width=.4pt] (418,47) rectangle ++(34,16);
\node[black] at (435,55) {244.2};
\path[fill=rawblue!7,draw=black!82,line width=.4pt] (418,31) rectangle ++(34,16);
\node[black] at (435,39) {124.3};
\node[] at (469,22) {8,192};
\path[fill=rawblue!28,draw=black!82,line width=.4pt] (452,79) rectangle ++(34,16);
\node[black] at (469,87) {444.5};
\path[fill=rawblue!26,draw=black!82,line width=.4pt] (452,63) rectangle ++(34,16);
\node[black] at (469,71) {407.1};
\path[fill=rawblue!15,draw=black!82,line width=.4pt] (452,47) rectangle ++(34,16);
\node[black] at (469,55) {244.2};
\path[fill=rawblue!7,draw=black!82,line width=.4pt] (452,31) rectangle ++(34,16);
\node[black] at (469,39) {124.3};
\node[] at (253,5) {Slots $D$ per system (columns) and assumed page latency $t_R$ in $\mu$s (rows)};
\end{tikzpicture}%
}

\newcommand{\TailRows}{%
SPDK Raw & 128 & 9.07 & 19.84 & 24.00\\
Two-pass & 32 & 12.38 & 5.54 & 13.38\\
RefillIO & 64 & 11.37 & 3.73 & 14.34\\
\midrule
Fixed cost & 128 & 10.10 & 9.24 & 17.26\\
Fixed cost & 8 & 14.78 & 0.79 & 15.10\\%
}
\newcommand{\DeliveryRows}{%
pread & 1/1 & 3.57 & 1/1 & 21.65\\
libaio & 32/32 & 3.64 & 32/32 & 20.62\\
io\_uring & 128/128 & 3.93 & 128/128 & 21.97\\
\quad + file & 32/32 & \textbf{3.74} & 32/32 & 22.64\\
\quad + pool & 32/128 & 3.88 & 32/32 & \textbf{22.71}\\
\quad + slots & 128/128 & 3.89 & 8/8 & 22.64\\
\midrule
SPDK Raw & 64/128 & 19.45 & 8/128 & 44.92\\
Fixed slot & 8/128 & 25.91 & 128/128 & 52.62\\
Two-pass & 32/128 & 24.77 & 128/128 & 45.61\\
RefillIO & 8/128 & 24.45 & 8/128 & 54.57\\
\midrule
Map + copy & 1/1 & 27.69 & 1/1 & 52.97\\%
}
\newcommand{\MeasuredPlot}{%
\begin{tikzpicture}[x=1bp,y=1bp,every node/.style={font=\chartfont,inner sep=0pt,outer sep=0pt}]
\path[draw=black!80,fill=graybar,line width=.4pt] (65.00,129.00) rectangle ++(10.00,6.00);
\node[anchor=west] at (78.00,132.00) {libaio};
\path[draw=black!80,fill=rawblue,line width=.4pt] (126.00,129.00) rectangle ++(10.00,6.00);
\node[anchor=west] at (139.00,132.00) {io\_uring (tuned)};
\path[draw=black!80,fill=stagemint,line width=.4pt] (217.00,129.00) rectangle ++(10.00,6.00);
\node[anchor=west] at (230.00,132.00) {SPDK Raw};
\path[draw=black!80,fill=tinyorange,line width=.4pt] (295.00,129.00) rectangle ++(10.00,6.00);
\draw[black!65,line width=.36pt] (301.00,129.00)--(305.00,133.00);
\draw[black!65,line width=.36pt] (297.00,129.00)--(303.00,135.00);
\draw[black!65,line width=.36pt] (295.00,131.00)--(299.00,135.00);
\node[anchor=west] at (308.00,132.00) {RefillIO};
\path[draw=black!80,fill=white,line width=.4pt] (366.00,129.00) rectangle ++(10.00,6.00);
\node[anchor=west] at (379.00,132.00) {Map + copy};
\node[anchor=east] at (22.00,29.00) {0};
\draw[black,line width=.45pt] (24.00,29.00)--(26.00,29.00);
\node[anchor=east] at (22.00,51.00) {8};
\draw[black,line width=.45pt] (24.00,51.00)--(26.00,51.00);
\draw[black!22,line width=.3pt] (26.00,51.00)--(241.00,51.00);
\node[anchor=east] at (22.00,73.00) {16};
\draw[black,line width=.45pt] (24.00,73.00)--(26.00,73.00);
\draw[black!22,line width=.3pt] (26.00,73.00)--(241.00,73.00);
\node[anchor=east] at (22.00,95.00) {24};
\draw[black,line width=.45pt] (24.00,95.00)--(26.00,95.00);
\draw[black!22,line width=.3pt] (26.00,95.00)--(241.00,95.00);
\node[anchor=east] at (22.00,117.00) {32};
\draw[black,line width=.45pt] (24.00,117.00)--(26.00,117.00);
\draw[black!22,line width=.3pt] (26.00,117.00)--(241.00,117.00);
\draw[black,line width=.45pt] (26.00,29.00)--(26.00,117.00);
\draw[black,line width=.45pt] (26.00,29.00)--(241.00,29.00);
\node[rotate=90] at (5.00,73.00) {GB/s};
\node[anchor=center] at (133.00,5.00) {(a) 512 B per read};
\node[anchor=center] at (61.83,21.00) {1 worker};
\path[draw=black!80,fill=graybar,line width=.4pt] (34.93,29.00) rectangle ++(9.80,1.88);
\draw[black,line width=.45pt] (39.83,30.79)--(39.83,30.92);
\draw[black,line width=.55pt] (37.63,30.79)--(42.03,30.79);
\draw[black,line width=.55pt] (37.63,30.92)--(42.03,30.92);
\path[draw=black!80,fill=rawblue,line width=.4pt] (45.93,29.00) rectangle ++(9.80,2.54);
\draw[black,line width=.45pt] (50.83,31.31)--(50.83,31.62);
\draw[black,line width=.55pt] (48.63,31.31)--(53.03,31.31);
\draw[black,line width=.55pt] (48.63,31.62)--(53.03,31.62);
\path[draw=black!80,fill=stagemint,line width=.4pt] (56.93,29.00) rectangle ++(9.80,7.56);
\draw[black,line width=.45pt] (61.83,35.70)--(61.83,36.95);
\draw[black,line width=.55pt] (59.63,35.70)--(64.03,35.70);
\draw[black,line width=.55pt] (59.63,36.95)--(64.03,36.95);
\path[draw=black!80,fill=tinyorange,line width=.4pt] (67.93,29.00) rectangle ++(9.80,11.79);
\draw[black!65,line width=.36pt] (76.93,29.00)--(77.73,29.80);
\draw[black!65,line width=.36pt] (72.93,29.00)--(77.73,33.80);
\draw[black!65,line width=.36pt] (68.93,29.00)--(77.73,37.80);
\draw[black!65,line width=.36pt] (67.93,32.00)--(76.72,40.79);
\draw[black!65,line width=.36pt] (67.93,36.00)--(72.72,40.79);
\draw[black!65,line width=.36pt] (67.93,40.00)--(68.72,40.79);
\draw[black,line width=.45pt] (72.83,39.85)--(72.83,41.09);
\draw[black,line width=.55pt] (70.63,39.85)--(75.03,39.85);
\draw[black,line width=.55pt] (70.63,41.09)--(75.03,41.09);
\path[draw=black!80,fill=white,line width=.4pt] (78.93,29.00) rectangle ++(9.80,15.79);
\draw[black,line width=.45pt] (83.83,44.52)--(83.83,44.95);
\draw[black,line width=.55pt] (81.63,44.52)--(86.03,44.52);
\draw[black,line width=.55pt] (81.63,44.95)--(86.03,44.95);
\node[anchor=center] at (133.50,21.00) {4 workers};
\path[draw=black!80,fill=graybar,line width=.4pt] (106.60,29.00) rectangle ++(9.80,5.79);
\draw[black,line width=.45pt] (111.50,34.46)--(111.50,35.02);
\draw[black,line width=.55pt] (109.30,34.46)--(113.70,34.46);
\draw[black,line width=.55pt] (109.30,35.02)--(113.70,35.02);
\path[draw=black!80,fill=rawblue,line width=.4pt] (117.60,29.00) rectangle ++(9.80,7.31);
\draw[black,line width=.45pt] (122.50,35.20)--(122.50,37.26);
\draw[black,line width=.55pt] (120.30,35.20)--(124.70,35.20);
\draw[black,line width=.55pt] (120.30,37.26)--(124.70,37.26);
\path[draw=black!80,fill=stagemint,line width=.4pt] (128.60,29.00) rectangle ++(9.80,29.24);
\draw[black,line width=.45pt] (133.50,56.41)--(133.50,59.94);
\draw[black,line width=.55pt] (131.30,56.41)--(135.70,56.41);
\draw[black,line width=.55pt] (131.30,59.94)--(135.70,59.94);
\path[draw=black!80,fill=tinyorange,line width=.4pt] (139.60,29.00) rectangle ++(9.80,45.38);
\draw[black!65,line width=.36pt] (148.60,29.00)--(149.40,29.80);
\draw[black!65,line width=.36pt] (144.60,29.00)--(149.40,33.80);
\draw[black!65,line width=.36pt] (140.60,29.00)--(149.40,37.80);
\draw[black!65,line width=.36pt] (139.60,32.00)--(149.40,41.80);
\draw[black!65,line width=.36pt] (139.60,36.00)--(149.40,45.80);
\draw[black!65,line width=.36pt] (139.60,40.00)--(149.40,49.80);
\draw[black!65,line width=.36pt] (139.60,44.00)--(149.40,53.80);
\draw[black!65,line width=.36pt] (139.60,48.00)--(149.40,57.80);
\draw[black!65,line width=.36pt] (139.60,52.00)--(149.40,61.80);
\draw[black!65,line width=.36pt] (139.60,56.00)--(149.40,65.80);
\draw[black!65,line width=.36pt] (139.60,60.00)--(149.40,69.80);
\draw[black!65,line width=.36pt] (139.60,64.00)--(149.40,73.80);
\draw[black!65,line width=.36pt] (139.60,68.00)--(145.98,74.38);
\draw[black!65,line width=.36pt] (139.60,72.00)--(141.98,74.38);
\draw[black,line width=.45pt] (144.50,71.27)--(144.50,76.31);
\draw[black,line width=.55pt] (142.30,71.27)--(146.70,71.27);
\draw[black,line width=.55pt] (142.30,76.31)--(146.70,76.31);
\path[draw=black!80,fill=white,line width=.4pt] (150.60,29.00) rectangle ++(9.80,51.37);
\draw[black,line width=.45pt] (155.50,77.54)--(155.50,83.96);
\draw[black,line width=.55pt] (153.30,77.54)--(157.70,77.54);
\draw[black,line width=.55pt] (153.30,83.96)--(157.70,83.96);
\node[anchor=center] at (205.17,21.00) {8 workers};
\path[draw=black!80,fill=graybar,line width=.4pt] (178.27,29.00) rectangle ++(9.80,10.01);
\draw[black,line width=.45pt] (183.17,38.17)--(183.17,39.63);
\draw[black,line width=.55pt] (180.97,38.17)--(185.37,38.17);
\draw[black,line width=.55pt] (180.97,39.63)--(185.37,39.63);
\path[draw=black!80,fill=rawblue,line width=.4pt] (189.27,29.00) rectangle ++(9.80,10.28);
\draw[black,line width=.45pt] (194.17,38.20)--(194.17,40.32);
\draw[black,line width=.55pt] (191.97,38.20)--(196.37,38.20);
\draw[black,line width=.55pt] (191.97,40.32)--(196.37,40.32);
\path[draw=black!80,fill=stagemint,line width=.4pt] (200.27,29.00) rectangle ++(9.80,53.49);
\draw[black,line width=.45pt] (205.17,72.39)--(205.17,88.18);
\draw[black,line width=.55pt] (202.97,72.39)--(207.37,72.39);
\draw[black,line width=.55pt] (202.97,88.18)--(207.37,88.18);
\path[draw=black!80,fill=tinyorange,line width=.4pt] (211.27,29.00) rectangle ++(9.80,67.24);
\draw[black!65,line width=.36pt] (220.27,29.00)--(221.07,29.80);
\draw[black!65,line width=.36pt] (216.27,29.00)--(221.07,33.80);
\draw[black!65,line width=.36pt] (212.27,29.00)--(221.07,37.80);
\draw[black!65,line width=.36pt] (211.27,32.00)--(221.07,41.80);
\draw[black!65,line width=.36pt] (211.27,36.00)--(221.07,45.80);
\draw[black!65,line width=.36pt] (211.27,40.00)--(221.07,49.80);
\draw[black!65,line width=.36pt] (211.27,44.00)--(221.07,53.80);
\draw[black!65,line width=.36pt] (211.27,48.00)--(221.07,57.80);
\draw[black!65,line width=.36pt] (211.27,52.00)--(221.07,61.80);
\draw[black!65,line width=.36pt] (211.27,56.00)--(221.07,65.80);
\draw[black!65,line width=.36pt] (211.27,60.00)--(221.07,69.80);
\draw[black!65,line width=.36pt] (211.27,64.00)--(221.07,73.80);
\draw[black!65,line width=.36pt] (211.27,68.00)--(221.07,77.80);
\draw[black!65,line width=.36pt] (211.27,72.00)--(221.07,81.80);
\draw[black!65,line width=.36pt] (211.27,76.00)--(221.07,85.80);
\draw[black!65,line width=.36pt] (211.27,80.00)--(221.07,89.80);
\draw[black!65,line width=.36pt] (211.27,84.00)--(221.07,93.80);
\draw[black!65,line width=.36pt] (211.27,88.00)--(219.51,96.24);
\draw[black!65,line width=.36pt] (211.27,92.00)--(215.51,96.24);
\draw[black!65,line width=.36pt] (211.27,96.00)--(211.51,96.24);
\draw[black,line width=.45pt] (216.17,89.49)--(216.17,104.71);
\draw[black,line width=.55pt] (213.97,89.49)--(218.37,89.49);
\draw[black,line width=.55pt] (213.97,104.71)--(218.37,104.71);
\path[draw=black!80,fill=white,line width=.4pt] (222.27,29.00) rectangle ++(9.80,76.14);
\draw[black,line width=.45pt] (227.17,95.24)--(227.17,111.64);
\draw[black,line width=.55pt] (224.97,95.24)--(229.37,95.24);
\draw[black,line width=.55pt] (224.97,111.64)--(229.37,111.64);
\node[anchor=east] at (275.00,29.00) {0};
\draw[black,line width=.45pt] (277.00,29.00)--(279.00,29.00);
\node[anchor=east] at (275.00,51.00) {15};
\draw[black,line width=.45pt] (277.00,51.00)--(279.00,51.00);
\draw[black!22,line width=.3pt] (279.00,51.00)--(494.00,51.00);
\node[anchor=east] at (275.00,73.00) {30};
\draw[black,line width=.45pt] (277.00,73.00)--(279.00,73.00);
\draw[black!22,line width=.3pt] (279.00,73.00)--(494.00,73.00);
\node[anchor=east] at (275.00,95.00) {45};
\draw[black,line width=.45pt] (277.00,95.00)--(279.00,95.00);
\draw[black!22,line width=.3pt] (279.00,95.00)--(494.00,95.00);
\node[anchor=east] at (275.00,117.00) {60};
\draw[black,line width=.45pt] (277.00,117.00)--(279.00,117.00);
\draw[black!22,line width=.3pt] (279.00,117.00)--(494.00,117.00);
\draw[black,line width=.45pt] (279.00,29.00)--(279.00,117.00);
\draw[black,line width=.45pt] (279.00,29.00)--(494.00,29.00);
\node[rotate=90] at (258.00,73.00) {GB/s};
\node[anchor=center] at (386.00,5.00) {(b) 4 KiB per read};
\node[anchor=center] at (314.83,21.00) {1 worker};
\path[draw=black!80,fill=graybar,line width=.4pt] (287.93,29.00) rectangle ++(9.80,5.08);
\draw[black,line width=.45pt] (292.83,33.63)--(292.83,34.34);
\draw[black,line width=.55pt] (290.63,33.63)--(295.03,33.63);
\draw[black,line width=.55pt] (290.63,34.34)--(295.03,34.34);
\path[draw=black!80,fill=rawblue,line width=.4pt] (298.93,29.00) rectangle ++(9.80,6.23);
\draw[black,line width=.45pt] (303.83,34.94)--(303.83,35.54);
\draw[black,line width=.55pt] (301.63,34.94)--(306.03,34.94);
\draw[black,line width=.55pt] (301.63,35.54)--(306.03,35.54);
\path[draw=black!80,fill=stagemint,line width=.4pt] (309.93,29.00) rectangle ++(9.80,8.66);
\draw[black,line width=.45pt] (314.83,36.93)--(314.83,38.07);
\draw[black,line width=.55pt] (312.63,36.93)--(317.03,36.93);
\draw[black,line width=.55pt] (312.63,38.07)--(317.03,38.07);
\path[draw=black!80,fill=tinyorange,line width=.4pt] (320.93,29.00) rectangle ++(9.80,9.92);
\draw[black!65,line width=.36pt] (329.93,29.00)--(330.73,29.80);
\draw[black!65,line width=.36pt] (325.93,29.00)--(330.73,33.80);
\draw[black!65,line width=.36pt] (321.93,29.00)--(330.73,37.80);
\draw[black!65,line width=.36pt] (320.93,32.00)--(327.86,38.92);
\draw[black!65,line width=.36pt] (320.93,36.00)--(323.86,38.92);
\draw[black,line width=.45pt] (325.83,38.57)--(325.83,39.26);
\draw[black,line width=.55pt] (323.63,38.57)--(328.03,38.57);
\draw[black,line width=.55pt] (323.63,39.26)--(328.03,39.26);
\path[draw=black!80,fill=white,line width=.4pt] (331.93,29.00) rectangle ++(9.80,11.93);
\draw[black,line width=.45pt] (336.83,40.17)--(336.83,41.49);
\draw[black,line width=.55pt] (334.63,40.17)--(339.03,40.17);
\draw[black,line width=.55pt] (334.63,41.49)--(339.03,41.49);
\node[anchor=center] at (386.50,21.00) {4 workers};
\path[draw=black!80,fill=graybar,line width=.4pt] (359.60,29.00) rectangle ++(9.80,16.97);
\draw[black,line width=.45pt] (364.50,45.32)--(364.50,46.67);
\draw[black,line width=.55pt] (362.30,45.32)--(366.70,45.32);
\draw[black,line width=.55pt] (362.30,46.67)--(366.70,46.67);
\path[draw=black!80,fill=rawblue,line width=.4pt] (370.60,29.00) rectangle ++(9.80,20.84);
\draw[black,line width=.45pt] (375.50,49.36)--(375.50,50.56);
\draw[black,line width=.55pt] (373.30,49.36)--(377.70,49.36);
\draw[black,line width=.55pt] (373.30,50.56)--(377.70,50.56);
\path[draw=black!80,fill=stagemint,line width=.4pt] (381.60,29.00) rectangle ++(9.80,33.71);
\draw[black,line width=.45pt] (386.50,56.05)--(386.50,67.46);
\draw[black,line width=.55pt] (384.30,56.05)--(388.70,56.05);
\draw[black,line width=.55pt] (384.30,67.46)--(388.70,67.46);
\path[draw=black!80,fill=tinyorange,line width=.4pt] (392.60,29.00) rectangle ++(9.80,41.54);
\draw[black!65,line width=.36pt] (401.60,29.00)--(402.40,29.80);
\draw[black!65,line width=.36pt] (397.60,29.00)--(402.40,33.80);
\draw[black!65,line width=.36pt] (393.60,29.00)--(402.40,37.80);
\draw[black!65,line width=.36pt] (392.60,32.00)--(402.40,41.80);
\draw[black!65,line width=.36pt] (392.60,36.00)--(402.40,45.80);
\draw[black!65,line width=.36pt] (392.60,40.00)--(402.40,49.80);
\draw[black!65,line width=.36pt] (392.60,44.00)--(402.40,53.80);
\draw[black!65,line width=.36pt] (392.60,48.00)--(402.40,57.80);
\draw[black!65,line width=.36pt] (392.60,52.00)--(402.40,61.80);
\draw[black!65,line width=.36pt] (392.60,56.00)--(402.40,65.80);
\draw[black!65,line width=.36pt] (392.60,60.00)--(402.40,69.80);
\draw[black!65,line width=.36pt] (392.60,64.00)--(399.14,70.54);
\draw[black!65,line width=.36pt] (392.60,68.00)--(395.14,70.54);
\draw[black,line width=.45pt] (397.50,67.80)--(397.50,73.06);
\draw[black,line width=.55pt] (395.30,67.80)--(399.70,67.80);
\draw[black,line width=.55pt] (395.30,73.06)--(399.70,73.06);
\path[draw=black!80,fill=white,line width=.4pt] (403.60,29.00) rectangle ++(9.80,43.80);
\draw[black,line width=.45pt] (408.50,70.85)--(408.50,74.68);
\draw[black,line width=.55pt] (406.30,70.85)--(410.70,70.85);
\draw[black,line width=.55pt] (406.30,74.68)--(410.70,74.68);
\node[anchor=center] at (458.17,21.00) {8 workers};
\path[draw=black!80,fill=graybar,line width=.4pt] (431.27,29.00) rectangle ++(9.80,30.24);
\draw[black,line width=.45pt] (436.17,57.95)--(436.17,60.53);
\draw[black,line width=.55pt] (433.97,57.95)--(438.37,57.95);
\draw[black,line width=.55pt] (433.97,60.53)--(438.37,60.53);
\path[draw=black!80,fill=rawblue,line width=.4pt] (442.27,29.00) rectangle ++(9.80,33.30);
\draw[black,line width=.45pt] (447.17,60.02)--(447.17,65.10);
\draw[black,line width=.55pt] (444.97,60.02)--(449.37,60.02);
\draw[black,line width=.55pt] (444.97,65.10)--(449.37,65.10);
\path[draw=black!80,fill=stagemint,line width=.4pt] (453.27,29.00) rectangle ++(9.80,65.88);
\draw[black,line width=.45pt] (458.17,82.17)--(458.17,104.93);
\draw[black,line width=.55pt] (455.97,82.17)--(460.37,82.17);
\draw[black,line width=.55pt] (455.97,104.93)--(460.37,104.93);
\path[draw=black!80,fill=tinyorange,line width=.4pt] (464.27,29.00) rectangle ++(9.80,80.04);
\draw[black!65,line width=.36pt] (473.27,29.00)--(474.07,29.80);
\draw[black!65,line width=.36pt] (469.27,29.00)--(474.07,33.80);
\draw[black!65,line width=.36pt] (465.27,29.00)--(474.07,37.80);
\draw[black!65,line width=.36pt] (464.27,32.00)--(474.07,41.80);
\draw[black!65,line width=.36pt] (464.27,36.00)--(474.07,45.80);
\draw[black!65,line width=.36pt] (464.27,40.00)--(474.07,49.80);
\draw[black!65,line width=.36pt] (464.27,44.00)--(474.07,53.80);
\draw[black!65,line width=.36pt] (464.27,48.00)--(474.07,57.80);
\draw[black!65,line width=.36pt] (464.27,52.00)--(474.07,61.80);
\draw[black!65,line width=.36pt] (464.27,56.00)--(474.07,65.80);
\draw[black!65,line width=.36pt] (464.27,60.00)--(474.07,69.80);
\draw[black!65,line width=.36pt] (464.27,64.00)--(474.07,73.80);
\draw[black!65,line width=.36pt] (464.27,68.00)--(474.07,77.80);
\draw[black!65,line width=.36pt] (464.27,72.00)--(474.07,81.80);
\draw[black!65,line width=.36pt] (464.27,76.00)--(474.07,85.80);
\draw[black!65,line width=.36pt] (464.27,80.00)--(474.07,89.80);
\draw[black!65,line width=.36pt] (464.27,84.00)--(474.07,93.80);
\draw[black!65,line width=.36pt] (464.27,88.00)--(474.07,97.80);
\draw[black!65,line width=.36pt] (464.27,92.00)--(474.07,101.80);
\draw[black!65,line width=.36pt] (464.27,96.00)--(474.07,105.80);
\draw[black!65,line width=.36pt] (464.27,100.00)--(473.31,109.04);
\draw[black!65,line width=.36pt] (464.27,104.00)--(469.31,109.04);
\draw[black!65,line width=.36pt] (464.27,108.00)--(465.31,109.04);
\draw[black,line width=.45pt] (469.17,105.56)--(469.17,112.01);
\draw[black,line width=.55pt] (466.97,105.56)--(471.37,105.56);
\draw[black,line width=.55pt] (466.97,112.01)--(471.37,112.01);
\path[draw=black!80,fill=white,line width=.4pt] (475.27,29.00) rectangle ++(9.80,77.69);
\draw[black,line width=.45pt] (480.17,103.02)--(480.17,110.18);
\draw[black,line width=.55pt] (477.97,103.02)--(482.37,103.02);
\draw[black,line width=.55pt] (477.97,110.18)--(482.37,110.18);
\end{tikzpicture}%
}
\newcommand{\EqualPlot}{%
\begin{tikzpicture}[x=1bp,y=1bp,every node/.style={font=\chartfont,inner sep=0pt,outer sep=0pt}]
\node[anchor=east] at (23.00,23.00) {0};
\draw[black,line width=.45pt] (25.00,23.00)--(27.00,23.00);
\node[anchor=east] at (23.00,44.00) {2};
\draw[black,line width=.45pt] (25.00,44.00)--(27.00,44.00);
\draw[black!22,line width=.3pt] (27.00,44.00)--(236.00,44.00);
\node[anchor=east] at (23.00,65.00) {4};
\draw[black,line width=.45pt] (25.00,65.00)--(27.00,65.00);
\draw[black!22,line width=.3pt] (27.00,65.00)--(236.00,65.00);
\node[anchor=east] at (23.00,86.00) {6};
\draw[black,line width=.45pt] (25.00,86.00)--(27.00,86.00);
\draw[black!22,line width=.3pt] (27.00,86.00)--(236.00,86.00);
\node[anchor=east] at (23.00,107.00) {8};
\draw[black,line width=.45pt] (25.00,107.00)--(27.00,107.00);
\draw[black!22,line width=.3pt] (27.00,107.00)--(236.00,107.00);
\draw[black,line width=.45pt] (27.00,23.00)--(27.00,107.00);
\draw[black,line width=.45pt] (27.00,23.00)--(236.00,23.00);
\node[rotate=90] at (6.00,65.00) {Ratio ($\times$)};
\path[draw=black!80,fill=rawblue,line width=.4pt] (76.00,115.00) rectangle ++(10.00,6.00);
\node[anchor=west] at (89.00,118.00) {512 B};
\path[draw=black!80,fill=rawblue,line width=.4pt] (39.62,23.00) rectangle ++(13.00,64.32);
\draw[black,line width=.45pt] (46.12,77.14)--(46.12,94.35);
\draw[black,line width=.6pt] (43.12,77.14)--(49.12,77.14);
\draw[black,line width=.6pt] (43.12,94.35)--(49.12,94.35);
\node[anchor=center] at (53.12,16.00) {8};
\path[draw=black!80,fill=rawblue,line width=.4pt] (91.88,23.00) rectangle ++(13.00,60.65);
\draw[black,line width=.45pt] (98.38,66.70)--(98.38,90.34);
\draw[black,line width=.6pt] (95.38,66.70)--(101.38,66.70);
\draw[black,line width=.6pt] (95.38,90.34)--(101.38,90.34);
\node[anchor=center] at (105.38,16.00) {32};
\path[draw=black!80,fill=rawblue,line width=.4pt] (144.12,23.00) rectangle ++(13.00,66.00);
\draw[black,line width=.45pt] (150.62,82.68)--(150.62,98.10);
\draw[black,line width=.6pt] (147.62,82.68)--(153.62,82.68);
\draw[black,line width=.6pt] (147.62,98.10)--(153.62,98.10);
\node[anchor=center] at (157.62,16.00) {64};
\path[draw=black!80,fill=rawblue,line width=.4pt] (196.38,23.00) rectangle ++(13.00,64.70);
\draw[black,line width=.45pt] (202.88,76.98)--(202.88,96.34);
\draw[black,line width=.6pt] (199.88,76.98)--(205.88,76.98);
\draw[black,line width=.6pt] (199.88,96.34)--(205.88,96.34);
\node[anchor=center] at (209.88,16.00) {128};
\path[draw=black!80,fill=tinyorange,line width=.4pt] (142.00,115.00) rectangle ++(10.00,6.00);
\draw[black!65,line width=.36pt] (148.00,115.00)--(152.00,119.00);
\draw[black!65,line width=.36pt] (144.00,115.00)--(150.00,121.00);
\draw[black!65,line width=.36pt] (142.00,117.00)--(146.00,121.00);
\node[anchor=west] at (155.00,118.00) {4 KiB};
\path[draw=black!80,fill=tinyorange,line width=.4pt] (53.62,23.00) rectangle ++(13.00,25.16);
\draw[black!65,line width=.36pt] (62.62,23.00)--(66.62,27.00);
\draw[black!65,line width=.36pt] (58.62,23.00)--(66.62,31.00);
\draw[black!65,line width=.36pt] (54.62,23.00)--(66.62,35.00);
\draw[black!65,line width=.36pt] (53.62,26.00)--(66.62,39.00);
\draw[black!65,line width=.36pt] (53.62,30.00)--(66.62,43.00);
\draw[black!65,line width=.36pt] (53.62,34.00)--(66.62,47.00);
\draw[black!65,line width=.36pt] (53.62,38.00)--(63.79,48.16);
\draw[black!65,line width=.36pt] (53.62,42.00)--(59.79,48.16);
\draw[black!65,line width=.36pt] (53.62,46.00)--(55.79,48.16);
\draw[black,line width=.45pt] (60.12,47.04)--(60.12,49.56);
\draw[black,line width=.6pt] (57.12,47.04)--(63.12,47.04);
\draw[black,line width=.6pt] (57.12,49.56)--(63.12,49.56);
\path[draw=black!80,fill=tinyorange,line width=.4pt] (105.88,23.00) rectangle ++(13.00,24.84);
\draw[black!65,line width=.36pt] (114.88,23.00)--(118.88,27.00);
\draw[black!65,line width=.36pt] (110.88,23.00)--(118.88,31.00);
\draw[black!65,line width=.36pt] (106.88,23.00)--(118.88,35.00);
\draw[black!65,line width=.36pt] (105.88,26.00)--(118.88,39.00);
\draw[black!65,line width=.36pt] (105.88,30.00)--(118.88,43.00);
\draw[black!65,line width=.36pt] (105.88,34.00)--(118.88,47.00);
\draw[black!65,line width=.36pt] (105.88,38.00)--(115.72,47.84);
\draw[black!65,line width=.36pt] (105.88,42.00)--(111.72,47.84);
\draw[black!65,line width=.36pt] (105.88,46.00)--(107.72,47.84);
\draw[black,line width=.45pt] (112.38,47.16)--(112.38,48.81);
\draw[black,line width=.6pt] (109.38,47.16)--(115.38,47.16);
\draw[black,line width=.6pt] (109.38,48.81)--(115.38,48.81);
\path[draw=black!80,fill=tinyorange,line width=.4pt] (158.12,23.00) rectangle ++(13.00,24.63);
\draw[black!65,line width=.36pt] (167.12,23.00)--(171.12,27.00);
\draw[black!65,line width=.36pt] (163.12,23.00)--(171.12,31.00);
\draw[black!65,line width=.36pt] (159.12,23.00)--(171.12,35.00);
\draw[black!65,line width=.36pt] (158.12,26.00)--(171.12,39.00);
\draw[black!65,line width=.36pt] (158.12,30.00)--(171.12,43.00);
\draw[black!65,line width=.36pt] (158.12,34.00)--(171.12,47.00);
\draw[black!65,line width=.36pt] (158.12,38.00)--(167.76,47.63);
\draw[black!65,line width=.36pt] (158.12,42.00)--(163.76,47.63);
\draw[black!65,line width=.36pt] (158.12,46.00)--(159.76,47.63);
\draw[black,line width=.45pt] (164.62,45.04)--(164.62,49.57);
\draw[black,line width=.6pt] (161.62,45.04)--(167.62,45.04);
\draw[black,line width=.6pt] (161.62,49.57)--(167.62,49.57);
\path[draw=black!80,fill=tinyorange,line width=.4pt] (210.38,23.00) rectangle ++(13.00,23.73);
\draw[black!65,line width=.36pt] (219.38,23.00)--(223.38,27.00);
\draw[black!65,line width=.36pt] (215.38,23.00)--(223.38,31.00);
\draw[black!65,line width=.36pt] (211.38,23.00)--(223.38,35.00);
\draw[black!65,line width=.36pt] (210.38,26.00)--(223.38,39.00);
\draw[black!65,line width=.36pt] (210.38,30.00)--(223.38,43.00);
\draw[black!65,line width=.36pt] (210.38,34.00)--(223.10,46.73);
\draw[black!65,line width=.36pt] (210.38,38.00)--(219.10,46.73);
\draw[black!65,line width=.36pt] (210.38,42.00)--(215.10,46.73);
\draw[black!65,line width=.36pt] (210.38,46.00)--(211.10,46.73);
\draw[black,line width=.45pt] (216.88,44.71)--(216.88,48.19);
\draw[black,line width=.6pt] (213.88,44.71)--(219.88,44.71);
\draw[black,line width=.6pt] (213.88,48.19)--(219.88,48.19);
\draw[black,dash pattern=on 2pt off 1.5pt,line width=.6pt] (27.00,33.50)--(236.00,33.50);
\node[anchor=center] at (131.50,3.00) {Common batch cap (reads)};
\end{tikzpicture}%
}

\newcommand{\RefillDiagram}{%
\begin{tikzpicture}[x=1bp,y=1bp,every node/.style={font=\chartfont,inner sep=0pt},
 block/.style={draw=black!85,line width=.5pt,minimum height=23bp,align=center,fill=white},
 arr/.style={-{Latex[length=3.5bp,width=3bp]},line width=.6pt}]
\draw[black!65,dashed,fill=black!3] (0,27) rectangle (240,113);
\node[anchor=west] at (6,104) {\textbf{One worker} and its private queues};
\node[block,minimum width=51bp] (cq) at (32,81) {Page CQ\\16 B CQE};
\node[block,minimum width=92bp,fill=rawblue!14] (slot) at (120,81) {Slot $x$ from CID\\buffer, serial};
\node[block,minimum width=51bp] (sq) at (208,81) {Read SQ\\64 B SQE};
\node[block,minimum width=51bp] (ids) at (32,46) {Check IDs};
\node[block,minimum width=92bp] (app) at (120,46) {Report status\\App consume $\to$ release};
\node[block,minimum width=51bp,fill=tinyorange!22] (pub) at (208,46) {Publish\\batch};
\node[block,minimum width=240bp,minimum height=20bp,fill=black!8] at (120,9) {Queue adapter and four modeled flash stacks};
\draw[arr] (32,19)--(ids.south); \draw[arr] (ids.north)--(cq.south);
\draw[arr] (cq.east)--(slot.west); \draw[arr] (slot.east)--(sq.west);
\draw[arr] (slot.south)--(app.north); \draw[arr] (app.east)--(pub.west);
\draw[arr] (sq.south)--(pub.north); \draw[arr] (pub.south)--(208,19);
\node at (120,-10) {System totals: 4 KiB serials, 32 KiB map};
\node at (120,-23) {\textbf{(a)} Reuse requires buffer release};
\begin{scope}[xshift=254bp]
\node[anchor=west] at (0,106) {\textbf{Page returns} in completion order};
\node[anchor=east] at (240,106) {Time $\longrightarrow$};
\node[anchor=west] at (0,87) {CID};
\foreach \x/\id in {57/3,96/0,135/2,174/1}{
 \draw[black!50,densely dotted] (\x,82)--(\x,16);
 \node[draw,minimum width=23bp,minimum height=14bp,fill=rawblue!14] at (\x,87) {$x=\id$};}
\foreach \y/\g in {60/2,22/4}{
 \node[anchor=west] at (0,\y) {$G=\g$};
 \draw[arr] (39,\y-7)--(239,\y-7);}
\foreach \x/\y/\w/\f in {57/60/39/24,135/60/39/24,57/22/117/48}{
 \path[draw,fill=tinyorange!50] (\x,\y-7) rectangle ++(\w,14);
 \path[draw,fill=stagemint] (\x+\w,\y-7) rectangle ++(\f,14);
 \node at (\x+\w/2,\y) {Gather}; \node at (\x+\w+\f/2,\y) {$F$};
 \draw[line width=1.1pt] (\x+\w+\f,\y-10)--(\x+\w+\f,\y+9);}
\node at (120,44) {refill 3, 0}; \node at (198,44) {refill 2, 1};
\node[anchor=east] at (238,6) {refill 3, 0, 2, 1};
\node at (120,-10) {$F$: CPU service per batch (illustrative)};
\node at (120,-23) {\textbf{(b)} When can slot 3 be reused?};
\end{scope}
\end{tikzpicture}%
}

\begin{document}
\date{}
\title{From Completions to Concurrency:\\Rethinking Host I/O for High-Bandwidth Flash}
\author{\authorblock}
\maketitle

\begin{abstract}
High-bandwidth flash (HBF) relies on high read concurrency to exploit flash-array parallelism. However, a host with ample completion-processing capacity can still leave too few reads outstanding to sustain target bandwidth: waiting for a batch to fill lets completed reads retain buffers that could otherwise issue new requests. We present RefillIO, a host I/O path that binds each command identifier (CID) to a registered buffer and issues replacements upon release, along with a slot-time budget separating CPU service capacity from buffer occupancy. Driving a closed-loop model of four HBF stacks with four-core host measurements, we evaluate 4\,KiB reads at an assumed 2.5~$\mu$s page-read latency against a 486.4\,GB/s target (95\% of a 512\,GB/s media budget). Under training-selected batch sizes, RefillIO sustains 496.21\,GB/s versus 199.07\,GB/s for unmodified SPDK Raw; with an 8-page batch, a simpler fixed-slot baseline also meets the target. At fixed per-page CPU cost, lowering the refill threshold from 128 to 8 pages raises mean read concurrency from 382 to 946 and modeled bandwidth by 40.4\%. In contrast, with zero added notification cost, this gap nearly vanishes when 8 and 128 act as work-conserving caps rather than wait thresholds. At 20~$\mu$s page-read latency, adding buffers alone has little effect because array parallelism limits throughput; once media parallelism scales up, host processing limits bandwidth again, with RefillIO sustaining 419.03\,GB/s versus 201.39\,GB/s for Raw at a cap of 128.
\end{abstract}

\section{Introduction}
High-bandwidth flash (HBF) exposes parallel flash arrays through a wide interface to support data-intensive workloads such as sparse inference and fine-grained random reads~\cite{ocp,huv3}. Sustaining 512\,GB/s (decimal) with 4\,KiB reads requires the host to retire and replace 125 million requests per second.

\begin{figure}[t]
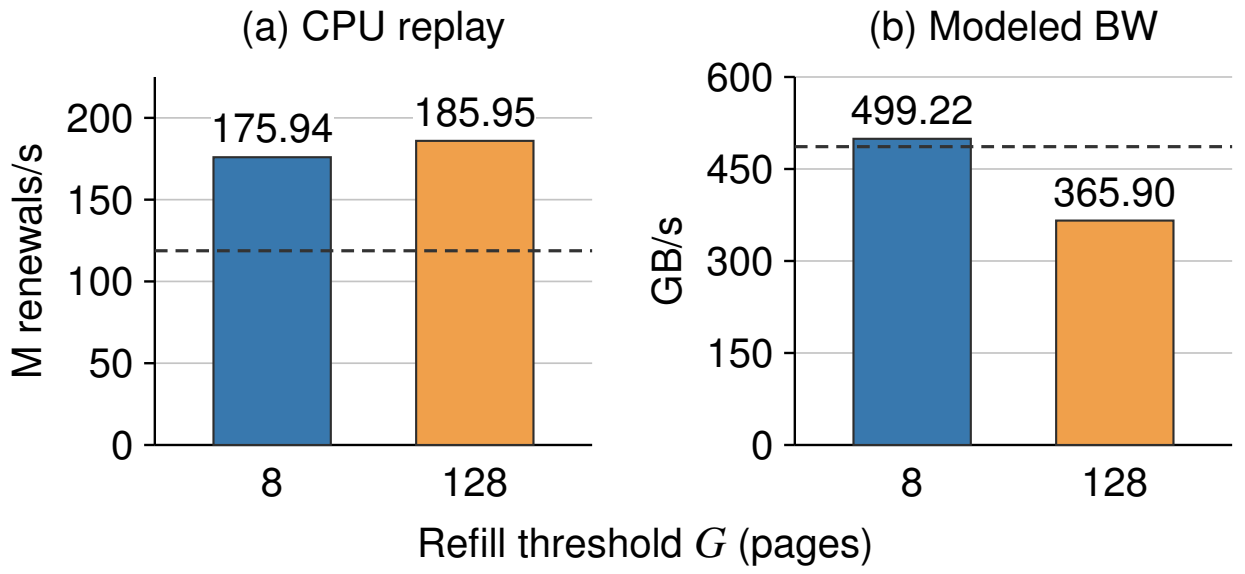

\centering\Motivation
\caption{\textbf{Host processing capacity and read bandwidth for RefillIO.} (a) Measured renewal rate on four cores with all responses ready; each renewal retires one completed read and publishes its replacement. (b) Modeled bandwidth at the corresponding refill thresholds. Dashed lines mark the experimental target (95\% of a 512\,GB/s media budget): 118.75 million renewals/s or 486.4\,GB/s.}
\label{fig:motivation}
\end{figure}

Host processing capacity alone, however, does not determine sustained read bandwidth. We define a \emph{renewal} as retiring one completed read and publishing its replacement. In a replay with all responses ready, four cores running RefillIO process 185.95 million renewals/s in batches of 128 versus 175.94 million renewals/s in batches of 8 (Figure~\ref{fig:motivation}(a)). Although both rates exceed the required target, the ranking reverses in a closed-loop simulation driven by these measured costs: the 128-page batch sustains only 365.90\,GB/s, whereas the 8-page batch sustains 499.22\,GB/s (Figure~\ref{fig:motivation}(b)).

The difference lies in when the host can reuse each buffer. A refill \emph{threshold} delays reuse until enough completions accumulate, whereas a batch \emph{cap} limits the number of completions processed per poll without imposing a minimum. Because a host replay starts with a full batch already ready, it masks this distinction.

We study independent reads whose addresses are known in advance, with out-of-order completions and immediate consumption. This paper makes two contributions:
\begin{itemize}
\setlength{\itemsep}{2pt}
\item \textbf{A fixed resource contract.} RefillIO binds each command identifier (CID) to a registered destination buffer for the queue lifetime. With independently tuned batch sizes, it achieves $2.49\times$ the modeled bandwidth of unmodified Storage Performance Development Kit (SPDK) Raw, and we show that a simpler fixed-slot baseline can also meet the target at small batches (\S\ref{sec:performance}).
\item \textbf{A slot-time budget.} Although the worker incurs a batch's CPU service cost once, every read in the batch retains its buffer throughout service. We formulate this constraint and quantify the trade-off between delaying buffer reuse and amortizing notification overhead (\S\ref{sec:slotbudget}, \S\ref{sec:concurrency}--\ref{sec:eager}).
\end{itemize}

We further evaluate flash latency and media parallelism (\S\ref{sec:limits}), response ordering and fragment interleaving (\S\ref{sec:order}), in-memory data delivery through consumption (\S\ref{sec:delivery}), and deployment constraints (\S\ref{sec:discussion}).

\begin{figure*}[t]
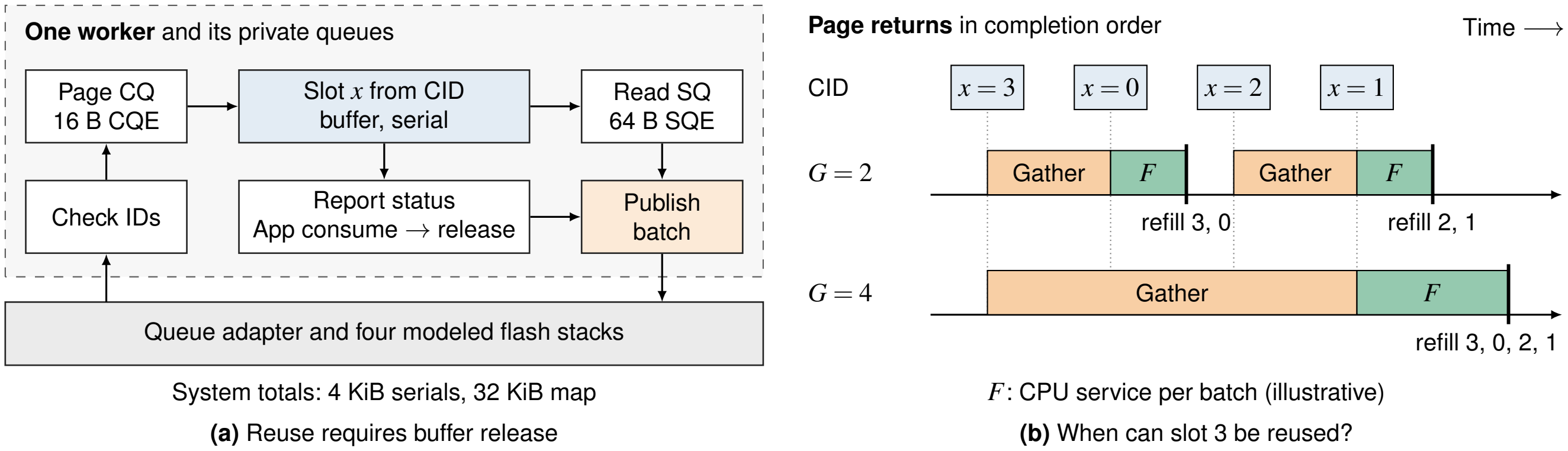

\centering\RefillDiagram
\caption{\textbf{Buffer ownership and refill timing.} (a) A completion queue entry (CQE) identifies a slot by CID; publishing its next submission queue entry (SQE) requires consumer release. Storage totals cover 1,024 slots across four workers and the base 32\,KiB fragment-tracking return map (\S\ref{sec:implementation}). (b) Slot 3 remains occupied during batch formation (Gather) and CPU service $F$; vertical ticks denote publication times.}
\label{fig:path}
\end{figure*}

\section{Background and Motivation}
\label{sec:background}
\subsection{High-Bandwidth Flash}

The Open Compute Project (OCP) specification defines the bandwidth of the HBF interface~\cite{ocp}, while recent simulators model how underlying flash behavior interacts with host requests~\cite{huv3}. In practice, the sustained service rate depends on sensing latency, resource contention, and access granularity: even a short random read can require a full page access.

Throughout this paper, we use decimal GB/s ($10^9$ bytes/s) and binary KiB (1,024 bytes). We distinguish the nominal \emph{interface rate} from the \emph{media budget}, the aggregate service rate configured across the four modeled stacks in \S\ref{sec:method}. We set our experimental target at 95\% of the 512\,GB/s media budget, or 486.4\,GB/s (118.75 million 4\,KiB reads/s); this target is a study threshold, not a device guarantee. When slower media cannot sustain the absolute target, we compare against a \emph{workload reference}: the modeled bandwidth for the same address streams under immediate, zero-cost refill.

\subsection{Host Processing Budget}
For $L$ useful bytes per read, target bandwidth $W$ in GB/s, and $C$ equally loaded workers, each worker has $CL/W$ ns per read. With $C=4$, $L=4096$, and $W=486.4$, each worker has 33.68\,ns for submission and completion processing combined. Because every read must traverse both stages, evaluating submission and completion separately---or summing their separate peak rates---would count each read twice.

SPDK preallocates request objects and uses a CID to locate a tracker~\cite{spdk,walker} linking each command to its request, callback, and payload. For repeated reads into a fixed buffer pool, however, the host can fix the CID-to-buffer mapping at initialization rather than chasing per-request metadata on every completion.

\subsection{Queue Depth and Read Concurrency}
Queue depth bounds the number of outstanding reads but does not determine it: a queue with 1,024 buffers cannot sustain 1,024 outstanding reads while completed results remain in those buffers. We count a read as \emph{outstanding} (or \emph{in-flight}) from logical submission until its last fragment returns. Because this interval includes queueing inside the host-to-flash adapter, the outstanding count differs from both active NAND operations and free submission entries.

Figure~\ref{fig:path}(b) illustrates why refill timing alters concurrency. Suppose reads complete in slot order 3, 0, 2, 1. With a threshold of 4, slot 3 remains occupied until slot 1 completes and the worker finishes servicing the full batch. With a threshold of 2, by contrast, the worker reuses slots 3 and 0 right after processing slot 0's completion. For the same sequence of completions, the device therefore observes different refill arrival patterns.

\paragraph{Design goals.}
RefillIO uses fixed buffer bindings to lower per-read processing cost while allowing a worker to publish replacements before unrelated reads complete, thereby limiting post-completion buffer retention.

\section{RefillIO Design}
\label{sec:design}
Figure~\ref{fig:path}(a) illustrates the RefillIO read path. A host-side queue adapter validates a page's incoming fragments and posts a page completion to the worker's completion queue. In our host measurements (\S\ref{sec:method}), this validation runs on the worker core and counts against its CPU budget, distinct from the backend flash simulator. Upon receiving a completion, the worker locates the buffer by CID, reports the result to the application, and issues a replacement read once the consumer releases the buffer.

\subsection{Fixed Buffer Ownership}
Each worker owns a private submission-and-completion queue pair with a fixed namespace, read size, and maximum queue depth, serving a disjoint subset of HBF return ports (16 of the 64 ports across four stacks in our setup). Each slot retains its destination buffer and return port until the queue drains; on reuse, the application supplies only a new source address and the worker assigns a new serial number.

Because reads can complete out of order, RefillIO indexes slots by CID rather than by ring position. Each slot entry stores a 32-bit serial number, and the slot index directly determines the aligned destination buffer address. At 1,024 slots, the serial-number array occupies 4\,KiB, excluding the 4\,MiB of page buffers, the submission and completion rings, the address stream, and the fragment checker's state.

\subsection{Page Completion Tracking}
In the OCP non-burst configuration, each host 4\,KiB read expands into 64 64-byte HBF sub-commands (fragments) with distinct fragment identifiers~\cite[pp.~54--57]{ocp}. Because these identifiers are independent of the host CID, the queue adapter identifies an outstanding page by its return port and page tag, then validates each fragment's position within the page.

Specifically, for each outstanding page, the checker records received positions in a 64-bit mask $S$. Given $k$ responses for the same page, it constructs a mask $M$ of their positions and accepts the group only if
\begin{equation}
 \operatorname{popcount}(M)=k \quad\text{and}\quad M\mathbin{\&}S=0.
 \label{eq:check}
\end{equation}
The first condition detects duplicates within the group, whereas the second detects positions received earlier. Receiving position 31 twice while omitting position 63 preserves the count of 64 but violates one of these conditions. After validation, the checker merges $M$ into $S$ and reports page completion only when all 64 bits are set. Neither check requires sorting the incoming fragments.

\subsection{Completion-Driven Refill}
For each completed page, the worker reports the completion (terminal) status and serial number, then updates the CID, destination pointer, and source address in the next preinitialized 64-byte submission entry. Because the submission ring advances independently of out-of-order slot reuse, each new SQE records the reused slot's CID and buffer pointer. Once the consumer releases the corresponding buffers, the worker publishes replacements for a verified \emph{prefix} without decoding the entire completion window.

\paragraph{Thresholds and caps.}
Under a refill threshold $G$, the worker waits until $G$ pages complete before servicing them. Under work-conserving refill, by contrast, an idle worker immediately processes $\min(r,B)$ pages, where $r>0$ is the number of ready completions and $B$ is the batch cap. Neither policy admits newly arriving completions into a batch that is already in service.

\paragraph{Progress at the end of a stream.}
A strict threshold can deadlock a finite stream. We observed a worker holding 127 completed pages with no outstanding reads because its other ports had drained and the remaining port's slots were all trapped in that incomplete batch, blocking the next read. We therefore wait for $\min(G,O_i)$ completions, where $O_i$ counts issued but unretired reads at worker $i$.

\subsection{Slot-Time Budget}
\label{sec:slotbudget}
Because the CPU services a batch once while every read in the batch retains its buffer throughout service, CPU throughput and buffer occupancy impose distinct constraints.

\paragraph{CPU service.}
Suppose worker $i$ retires $N_i$ reads in batches of at most $G$ pages, each batch requiring $F_i$ ns of CPU service. If a partial final batch incurs the same service time, the total elapsed time $T$ satisfies
\begin{equation}
 T\ \geq\ \max_i\left\lceil N_i/G\right\rceil F_i .
 \label{eq:capacity}
\end{equation}
The worker with the largest service demand sets this lower bound; aggregate CPU throughput can therefore conceal an overloaded worker because other workers cannot issue replacements on its private ports.

\paragraph{Buffer occupancy.}
For read $j$ on worker $i$, let $a_j$ denote the issue time and $d_j$ the arrival time of its final fragment. The batch becomes ready at $h_j$, and the previous batch on worker $i$ releases its slots at $p_j$ (zero for the first batch). If the worker releases the slot at $r_j$, the post-completion holding time is
\begin{equation}
 r_j-d_j=(h_j-d_j)+\max(0,p_j-h_j)+F_i.
 \label{eq:hold}
\end{equation}
The three terms represent batch formation, queueing behind earlier batches on worker $i$, and CPU service, respectively. Across the run, the mean number of outstanding reads is $\sum_j(d_j-a_j)/T$; all remaining slots either hold completed reads or sit idle as ports exhaust their inputs.

Let $D$ denote the total number of slots (1,024 by default), $N$ the number of reads, and $I$ the cumulative idle slot-time across all slots. Each read occupies a slot while outstanding ($A=d-a$), waiting for batch formation or worker service ($H$), and receiving CPU service ($F$). Integrating slot occupancy across all $D$ slots from initial submission at time zero through final drain and dividing by $N$ yields
\begin{equation}
 \overline{A}+\overline{H}+\overline{F}+I/N=DT/N,
 \label{eq:budget}
\end{equation}
where bars denote means over reads. For a fixed batch service time per worker, $\overline{F}=\sum_i N_i F_i/N$ because every read in a batch retains its slot until publication. Sustaining bandwidth $W$ requires the left-hand side to be at most $DL/W$ ns. Consequently, a system can satisfy the CPU constraint in Eq.~(\ref{eq:capacity}) yet still fail the slot-time budget in Eq.~(\ref{eq:budget}).

\section{Implementation}
\label{sec:implementation}
Our prototype uses private submission and completion queues (SQ and CQ) in host memory. The queue adapter exposes page completions to the worker without assuming that HBF hardware implements NVMe queues.

\subsection{Vectorized Fragment Validation}
Within a 14-bit fragment identifier, our base mapping assigns six bits to the fragment position within the page, five bits to the local slot index, and three bits to the generation counter. The resulting return map requires 32\,KiB across 64 ports, with 32 local-slot entries ($2^5$) of 16 bytes per port; we vary this allocation with queue depth in \S\ref{sec:limits}.

The AVX-512 checker folds 16 or 64 consecutive responses sharing a port, page tag, and completion status into the mask $M$ in Eq.~(\ref{eq:check}), whereas contiguous runs shorter than 16 fall back to scalar checks. In simulation, the adapter associates fragments with pages using only the return port, returned fragment ID, and completion status, while a wider simulator-only handle independently audits the mapping.

\subsection{Queue Management}
RefillIO processes each batch in a single CQ traversal. Let $P$ be the next unpublished serial number and $\mathrm{ser}[x]$ the serial number currently stored in slot $x$; initially, every live serial number is less than $P$. For completion $j$ in a batch of $G$ (indexed from zero), the worker reports $\mathrm{ser}[x]$ and assigns $P+G-1-j$ to the slot. Reverse assignment matches SPDK Raw's LIFO tracker reuse order but is not required for correctness.

A duplicate completion for slot $x$ within the same batch encounters $\mathrm{ser}[x]\ge P$ and fails validation before publication. Otherwise, all newly assigned serial numbers are distinct and strictly less than $P+G$, so advancing $P$ by $G$ restores the invariant. Before advancing the submission tail, the worker also checks the phase bit, queue identifier, submission head, and available SQ space. A malformed batch halts processing before publishing replacements; it does not roll back private slot updates.

\subsection{Prefix Publication}
To test prefix publication for an 8-page batch, the worker populates 16 slots on one port, validates the first eight completions, and updates both queues while leaving the remaining eight slots live. A guard-page test verifies that the first batch can be published without reading the second half, and a separate test confirms that corrupting the second half prevents further SQ advancement without invalidating the first publication.

\paragraph{Variable-length batches.}
While the timed host implementation processes aligned, fixed-size prefixes, a separate variable-length CQ consumer scans phase bits up to the batch cap or the first unready entry. It verifies SQ space for the actual count, masks both ring indices, and toggles the expected phase bit upon CQ wraparound.

We verified command bytes and serial numbers across all 512 starting positions and lengths 1--128, along with negative tests covering duplicate completions, insufficient SQ space, and serial-number overflow. These unit tests establish queue correctness rather than variable-length processing costs. Overall, the prototype assumes one terminal response per command, immediate consumption, and no concurrent queue reset.

\section{Evaluation}
\label{sec:evaluation}
We evaluate RefillIO by addressing three questions:
\begin{itemize}
\setlength{\itemsep}{1pt}
\item How does fixed buffer ownership affect host processing overhead and modeled read throughput (\S\ref{sec:overhead}--\ref{sec:performance})?
\item Under what conditions does batching limit read concurrency despite sufficient CPU capacity (\S\ref{sec:concurrency}--\ref{sec:eager})?
\item How sensitive are these results to media parallelism, response ordering, and data movement (\S\ref{sec:limits}--\ref{sec:delivery})?
\end{itemize}

\subsection{Experimental Setup}
\label{sec:method}
We pin four workers to separate physical cores of an Intel Xeon Silver 4310. Each worker owns 256 logical slots and two 512-entry rings for 64-byte submissions and 16-byte completions. All paths batch notifications but retain one command and status per page.

\paragraph{Baselines.}
We evaluate two public APIs in the unmodified SPDK library (revision \texttt{189f1574})~\cite{spdk}: the namespace path (NS) invokes the namespace read API, whereas Raw submits a premapped command with a single page pointer. Both paths poll for completions and defer submission notifications. Our benchmark harness supplies allocation and address translation for private RAM queues, with doorbell writes targeting host memory locations rather than PCIe registers. To ensure that SPDK remains unmodified, we verify source, object, and library hashes as well as the linked entry points without initializing an NVMe device.

We also compare against two specialized baselines. Fixed slot maintains a validity flag and permanent buffer binding but reconstructs each command from scratch; Two-pass collects ready slots in one pass and updates command templates in a second traversal; RefillIO combines both traversals. All five paths share the host-side adapter's fragment checker and page CQ, and only sensitivity tests deliver validated page identifiers directly by bypassing the CQ.

\paragraph{Host replay.}
In each host replay, every worker validates synthetic fragment responses arriving from 16 private ports, generates page completions, retires requests, selects replacement addresses, and publishes new SQEs. We permute pages within each port and fragment positions within each page, keeping the 64 responses per page contiguous except in \S\ref{sec:order}. The synthetic trace repeats every 16 windows (each window spanning a worker's 256 slots). Timing covers initializing and validating live entries while excluding trace generation, port demultiplexing, initial submission, final drain, data movement, and arrival delays; separate audits verify command bytes and serial numbers across ring wraparound.

We select the batch size $B\in\{8,32,64,128\}$ that minimizes total replay time for each path across three training trace inputs. For each of six held-out trace inputs, we run the paths in a randomized order and then in reverse, with each worker performing 262,144 renewals per run. Each run is timed from the earliest worker start to the latest worker finish, and the two runs on a given input form a pair. We compute throughput by dividing total renewals by the sum of run durations (over both runs for per-input rates, and over all six inputs for aggregate rates).

\paragraph{Per-worker service time.}
For worker $i$, we average the measured elapsed time per page $f_i$ over both runs. The closed-loop model serializes batches per worker: after $G$ completions accumulate, the worker spends $F_i=\operatorname{round}(G f_i)$ ns servicing the batch before publishing replacements. We initially set $G=B$ and charge partial batches the full service time. Note that the adapter enforces this threshold; SPDK itself can return fewer completions than the poll limit~\cite{spdk}.

\paragraph{Closed-loop flash model.}
We instantiate four independent stack frontends from the HBFSim simulator paired with its online MQSim flash-backend adapters~\cite{huv3,slug}. Each stack has 16 modules (channels)---yielding 64 return ports across the system---along with 256 media admission slots and a reduced 1\,GiB address space. By default, each channel maps to 16 single-plane chips (one core die per channel)~\cite{slug}, and each port (module) allows up to 1,024 outstanding packets. We disable data caching while allowing concurrent requests to the same page to merge, so each cold page in the primary workload incurs one media submission. The model imposes no shared upstream bandwidth constraint.

Each workload stream contains 32,768 aligned 4\,KiB reads distributed evenly across the 64 ports. Each port reads distinct cold pages in seeded random order and retains 16 host credits out of the 1,024 slots. Although the per-port address order is fixed, cross-port interleaving may vary. The initial 1,024 reads incur no host submission cost, and timing ends at the later of device drain and final host release. We divide total useful bytes by total elapsed time across all six streams, and a stream meets the target at 486.4\,GB/s or higher.

We assume a page-read latency of 2.5~$\mu$s to stress the host path rather than to model a commercial device. Because the closed-loop model replays measured CPU costs instead of driving a live device, host service times exclude gaps between fragment arrivals.

\paragraph{Measurement boundaries.}
The three evaluation regimes are distinct: host replay measures CPU capacity, closed-loop simulation estimates read bandwidth, and the memory-backed file experiment measures data delivery through consumption (\S\ref{sec:delivery}). We archive worker timestamps, execution order, and simulation logs for reproducibility; results that reuse the same address inputs are not independent replications.

\subsection{Host Processing Overhead}
\label{sec:overhead}
\begin{table}[t]
\centering
\caption{\textbf{Host processing capacity with full-window validation.} Four cores publish 64 pages per batch. Rate and range are in millions of renewals/s. Pass counts the inputs for which the paired rate reaches 118.75 million renewals/s.}
\label{tab:steps}
\small\setlength{\tabcolsep}{4.4pt}
\begin{tabular*}{\columnwidth}{@{\extracolsep{\fill}}lrrr@{}}\toprule
Path & Rate & Min--max & Pass\\\midrule
\StepRows\bottomrule
\end{tabular*}
\end{table}

To isolate request processing overhead from refill timing, we validate the entire 256-slot window before publishing replacements in batches of 64. Relative to Raw, Fixed slot raises throughput from 50.81 to 131.28 million renewals/s ($2.58\times$, Table~\ref{tab:steps}), while Two-pass and RefillIO reach 156.35 and 173.05 million renewals/s, respectively. Thus, Fixed slot captures most of the gain over Raw without combining the two traversals. Because this comparison spans both command construction and completion processing, it does not isolate individual instructions.

\paragraph{Submission queue writes.}
SPDK Raw issues four non-temporal stores per command. To isolate the effect of store type without modifying SPDK, we build two fixed-slot variants that construct a full command using four 16-byte stores per command and one fence per batch. In a four-core replay of 32-page prefixes across 12 additional paired inputs, cached stores yield a median of 119.43 million renewals/s (interquartile range 92.82--120.93), whereas non-temporal stores yield 93.09 million/s (81.52--106.77), compared with 48.83 million/s for Raw. This memory-queue replay neither measures PCIe write latency nor isolates how much of SPDK's total overhead stems from store instructions.

\begin{figure*}[t]
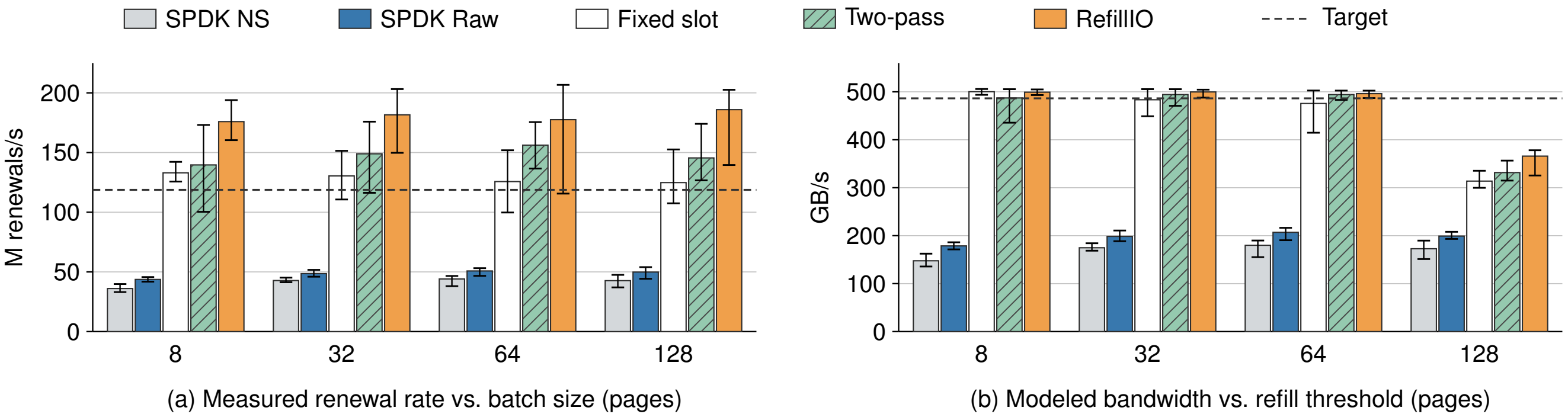

\centering\GridPlot
\caption{\textbf{Sensitivity to batch size.} (a) Measured renewal rate on four cores. (b) Modeled bandwidth with the indicated refill threshold. All paths use private queues and a common page completion format. Bars aggregate six paired inputs; whiskers span individual input rates. Fixed slot was measured in a separate paired replay.}
\label{fig:grid}
\end{figure*}

\subsection{Modeled Read Throughput}
\label{sec:performance}

With prefix publication and independently selected batch sizes, RefillIO reaches 177.55 million renewals/s versus 49.86 million/s for Raw ($3.56\times$, Table~\ref{tab:selected}). Modeled bandwidth rises correspondingly from 199.07 to 496.21\,GB/s ($2.49\times$), or 96.92\% of the 512\,GB/s media budget, while Two-pass achieves 494.32\,GB/s and meets the target on five of the six inputs.

\begin{table}[t]
\centering
\caption{\textbf{Four-core results at batch sizes selected on training inputs.} In simulation, each selected $B$ acts as the refill threshold ($G=B$). CPU: measured throughput in millions of renewals/s. BW: modeled bandwidth in GB/s through drain. Flight: mean outstanding reads. Pass: streams reaching 486.4\,GB/s. Fixed slot uses a separate paired replay.}
\label{tab:selected}
\small\setlength{\tabcolsep}{3.7pt}
\begin{tabular*}{\columnwidth}{@{\extracolsep{\fill}}lrrrrr@{}}\toprule
Path & $B$ & CPU & BW & Flight & Pass\\\midrule
\SelectedRows\bottomrule
\end{tabular*}
\end{table}

\paragraph{Batch size.}
Neither SPDK interface meets the target at any tested batch size on any input (Figure~\ref{fig:grid}). Even with the best fixed batch sizes chosen in hindsight, Raw reaches only 206.99\,GB/s, compared with 499.73\,GB/s for RefillIO. At 8, 32, and 64 pages, RefillIO meets the target on all six inputs; Two-pass meets it on five inputs at each size, though the failing input varies with batch size.

\paragraph{Full-command baseline.}
In a separate paired replay, we apply the same training-selection and validation protocol to Fixed slot and RefillIO. Both select 32 pages per batch, yielding modeled bandwidths of 483.47\,GB/s for Fixed slot (4/6 inputs passing) and 500.05\,GB/s for RefillIO (6/6 passing). At 8 pages, however, Fixed slot achieves 500.18\,GB/s and meets the target on all six inputs despite reconstructing each command. Table~\ref{tab:selected} retains the original RefillIO measurements for comparability across the primary paths.

\paragraph{Timing variability.}
At 8 pages, RefillIO achieves higher aggregate bandwidth than Two-pass even though it outperforms Two-pass on only one of the six inputs. This reversal is driven by a single slow run on that input, where the slowest Two-pass worker takes 51.55\,ns/page versus 22.83\,ns/page in the paired reverse run. Evaluated separately, those two runs yield 315.92 and 505.22\,GB/s in simulation; the aggregate includes both runs.

Moreover, per-worker averaging excludes start-time skew and attenuates slow runs. At 64 pages, RefillIO's lowest aggregate replay rate is 115.60 million renewals/s, yet the slowest worker on that input averages 27.96\,ns/page---below its 33.68\,ns budget. Consequently, the model reaches 486.99\,GB/s even though aggregate replay throughput falls below 118.75 million renewals/s.

\begin{figure*}[t]
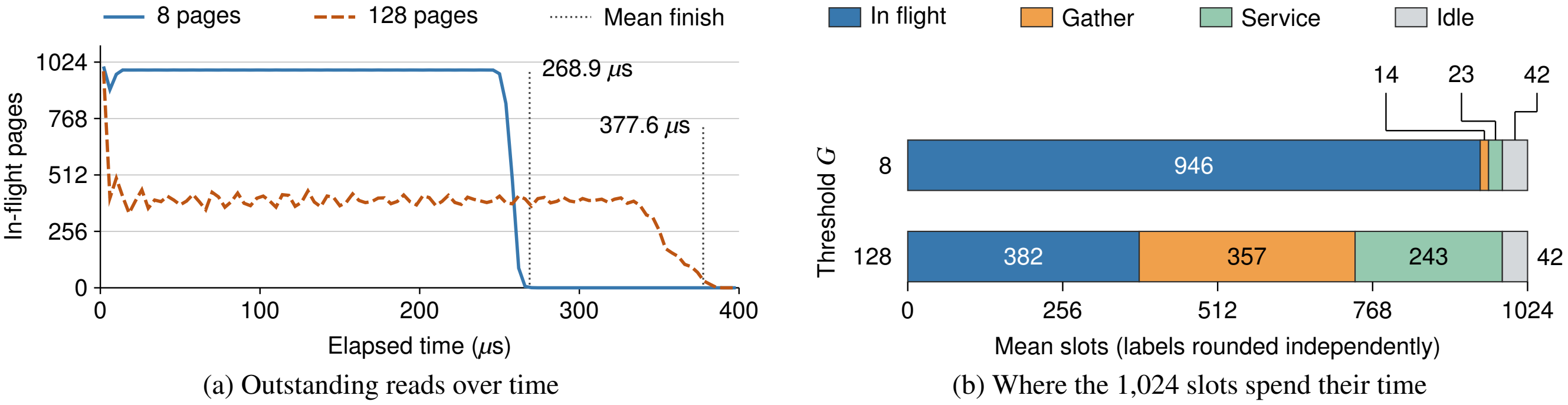

\centering
\begin{minipage}[b]{.49\textwidth}\centering\TracePlot\par\small (a) Outstanding reads over time\end{minipage}\hfill
\begin{minipage}[b]{.49\textwidth}\centering\Occupancy\par\small (b) Where the 1,024 slots spend their time\end{minipage}
\caption{\textbf{Occupancy of 1,024 slots at fixed per-page cost.} (a) Mean outstanding reads in 4~$\mu$s intervals across six inputs; completed streams contribute zero thereafter, and vertical dotted lines mark mean finish times. (b) Mean occupancy over each stream's actual duration, grouping batch formation ($h_j-d_j$) as Gather and worker queueing plus CPU service ($\max(0,p_j-h_j)+F_i$) as Service. Slots become idle as ports exhaust their inputs.}
\label{fig:slots}
\end{figure*}

\paragraph{CPU throughput bound.}
For each input, let $c_i$ denote worker $i$'s lowest measured cost in ns/page across both SPDK APIs and all four batch sizes. Assuming perfect load balancing and zero device service time gives an optimistic upper bound of $4096\sum_i 1/c_i$\,GB/s, whose maximum across the six inputs is 222.48\,GB/s. This bound applies only to the measured costs and assigned host responsibilities.

\subsection{Read Concurrency and Tail Latency}
\label{sec:concurrency}
At $G=128$, both RefillIO and Two-pass satisfy the CPU constraint in Eq.~(\ref{eq:capacity}) on all six inputs, yet neither meets the bandwidth target. We use the slot-time budget (\S\ref{sec:slotbudget}) to diagnose this shortfall.

\paragraph{Refill threshold.}
Because Figure~\ref{fig:motivation} varies both CPU cost and refill timing, we isolate the threshold $G$ by reusing the 8-page replay measurements. Specifically, worker $i$ incurs $F_i$ ns for 8 pages and exactly $16F_i$ ns for 128 pages without further rounding, which differs slightly from using the cost measured at 128 pages.

\begin{table}[t]
\centering
\caption{\textbf{Effect of the refill threshold at fixed per-page cost.} At 128 pages, scaling the 8-page cost by 16 yields 355.48\,GB/s, whereas the measured 128-page cost yields 365.90\,GB/s in Figure~\ref{fig:motivation}. Zero removes CPU service time only. Gather counts slots awaiting batch formation.}
\label{tab:gate}
\small\setlength{\tabcolsep}{4pt}
\begin{tabular*}{\columnwidth}{@{\extracolsep{\fill}}lrrrrr@{}}\toprule
Cost & $G$ & Flight & Gather & GB/s & Pass\\\midrule
\GateRows\bottomrule
\end{tabular*}
\end{table}

Reducing $G$ from 128 to 8 increases modeled bandwidth from 355.48 to 499.22\,GB/s (40.4\%, Table~\ref{tab:gate}), shifting pass counts from 0/6 to 6/6 streams. The 486.4\,GB/s target allows 275.94~$\mu$s for 32,768 reads, whereas even with full service time charged to partial batches, the busiest worker requires at most 203.78~$\mu$s of CPU service.

\paragraph{Slot occupancy.}
Figure~\ref{fig:slots} decomposes slot unavailability using Eq.~(\ref{eq:hold}). With 128-page batches, completed reads occupy an average of 356.7 slots awaiting batch formation and another 243.3 slots during service, leaving only 382.3 reads outstanding on average. With 8-page batches, slots awaiting batch formation drop to 13.8 and mean read concurrency climbs to 945.7, while mean idle slots change little between the two thresholds.

Under Eq.~(\ref{eq:budget}), sustaining 486.4\,GB/s with 1,024 slots and 4\,KiB reads permits 8.62~$\mu$s per slot cycle. At fixed per-page cost (Table~\ref{tab:gate}), CPU service takes 0.18~$\mu$s per 8-page batch versus 2.80~$\mu$s per 128-page batch. Mean issue-to-release time plus idle time per read totals $8.06+0.34=8.40$~$\mu$s at $G=8$, compared with $11.32+0.48=11.80$~$\mu$s at $G=128$; only the latter exceeds the 8.62~$\mu$s budget. Lowering $G$ also improves bandwidth on the two inputs that have no partial batches under either policy.

\paragraph{Zero-cost control.}
When CPU service time is set to zero, both thresholds meet the target on every input. Although $G=128$ still lowers concurrency, 739.3 outstanding reads suffice to sustain 495.69\,GB/s. The throughput drop at nonzero CPU cost therefore reflects the combined penalty of waiting for a full batch and holding its buffers throughout processing.

\begin{table}[t]
\centering
\caption{\textbf{Modeled tail latency by stage.} Columns report 99th percentiles ($\mu$s) from issue to final response ($A$), response to release ($H+F$), and issue to release (Total). The first three rows use measured costs at training-selected thresholds ($G=B$); the last two hold RefillIO's per-page cost fixed.}
\label{tab:tails}
\small\setlength{\tabcolsep}{3pt}
\begin{tabular*}{\columnwidth}{@{\extracolsep{\fill}}lrrrr@{}}\toprule
Path & $G$ & $A$ & $H+F$ & Total\\\midrule
\TailRows\bottomrule
\end{tabular*}
\end{table}

\paragraph{Tail latency.}
Earlier refill shifts delay from the host to the device path (Table~\ref{tab:tails}). At fixed per-page cost, reducing $G$ from 128 to 8 cuts the 99th percentile (p99) response-to-release delay from 9.24 to 0.79~$\mu$s, whereas issue-to-response p99 rises from 10.10 to 14.78~$\mu$s because more reads contend in the device. Overall, total p99 latency drops from 17.26 to 15.10~$\mu$s. We rank all 196,608 reads independently for each stage (including fill and drain), so stage percentiles need not sum to the total.

Notably, Two-pass at 32 pages achieves the lowest total p99 (13.38~$\mu$s) despite minimizing neither component. To see why, we classify reads by when they cross a post hoc 14~$\mu$s latency cutoff (placed between Two-pass's 13.38~$\mu$s and RefillIO's 14.34~$\mu$s total p99). At 8 pages, 2,955 RefillIO reads exceed 14~$\mu$s by the final response and another 687 exceed it before release; at 64 pages, the counts reverse to 292 and 2,198. Two-pass at 32 pages balances the two stages (625 and 1,257 reads), leaving only 0.96\% above 14~$\mu$s, though both implementation and batch size vary in this comparison.

\subsection{Batch Caps and Notification Costs}
\label{sec:eager}
\begin{table}[t]
\centering
\caption{\textbf{Sensitivity to the batch cap and per-batch cost.} Modeled GB/s through drain for one input at 2.5~$\mu$s. With a cap of 128, $\bar{k}$ denotes the mean number of completions processed per nonempty poll. The added cost $c_0$ is a sensitivity parameter, not a measured memory-mapped I/O (MMIO) latency.}
\label{tab:eager}
\small\setlength{\tabcolsep}{3pt}
\begin{tabular*}{\columnwidth}{@{\extracolsep{\fill}}rrrrrr@{}}\toprule
 & \multicolumn{4}{c}{Maximum pages per poll $B$}&\\
\cmidrule(lr){2-5}
$c_0$ (ns)&8&32&64&128&$\bar{k}$\\\midrule
\CostRows\bottomrule
\end{tabular*}
\end{table}

Under work-conserving refill, an idle worker processes $k=\min(r,B)$ ready completions in $c_0+c_{1i}k$ ns (rounded once). We derive worker $i$'s marginal cost $c_{1i}$ from the 8-page replay (Table~\ref{tab:gate}) and extrapolate linearly down to a single completion. We then vary $c_0$ to model additional serialized per-batch work, such as notification overhead, rather than measured hardware doorbell latency.

\paragraph{Effect of the poll limit.}
With $c_0=0$, caps of 8 and 128 yield 499.02 and 499.27\,GB/s across all six inputs, respectively; both meet the target on every input and average only 1.03 completions per batch. On the first input alone, a threshold of 128 yields 351.78\,GB/s even when service time scales with actual batch size, whereas a cap of 128 yields 494.35\,GB/s. The 40.4\% gain in Table~\ref{tab:gate} therefore stems from waiting for a full batch, not from an inherent advantage of small poll caps. In contrast, substituting Raw's measured per-page cost at 128 pages yields only 206.99\,GB/s under the same cap of 128, with none of the six inputs meeting the target.

\paragraph{Per-batch overhead.}
When per-batch overhead reaches 500\,ns, a cap of 8 bottlenecks throughput at 189.6\,GB/s on the first input (Table~\ref{tab:eager}), whereas a larger cap amortizes $c_0$ over completions that naturally accumulate during service. Across all six inputs at $c_0=500$\,ns, caps of 64 and 128 achieve 498.33 and 499.72\,GB/s, with negligible difference between them. We also vary the marginal cost on the first input at $c_0=100$\,ns and $B=128$: scaling $c_{1i}$ from $0.75\times$ to $1.5\times$ its measured value lowers throughput from 493.67 to 444.14\,GB/s.

\paragraph{Feasible batch sizes.}
To screen feasible batch sizes before running full simulations, let $\tau=CL/W$ ns denote the mean interarrival time per worker at the target rate and $t_R$ denote the assumed page-read latency (in ns). For full batches of size $g$ with continuous service times, the CPU constraint requires $c_0/g+\max_i c_{1i}\leq\tau$. Assuming uniformly spaced responses gives a mean batch formation delay of $(g-1)\tau/2$. Substituting these terms into Eq.~(\ref{eq:budget}) while neglecting device contention, idle drain, and latency beyond $t_R$ yields
\begin{equation}
 \widehat D_{\min}(g)=\left\lceil\frac{W}{L}\left[t_R+c_0+g\bar c_1+\frac{(g-1)\tau}{2}\right]\right\rceil,
 \label{eq:screen}
\end{equation}
where all times are in ns and $\bar c_1$ is the mean per-page cost across equally loaded workers. For positive slack $s=\tau-\max_i c_{1i}$, the candidate batch-size interval is
\[
 \max(1,\lceil c_0/s\rceil)\le g\le
 \left\lfloor\frac{DL/W-t_R-c_0+\tau/2}{\bar c_1+\tau/2}\right\rfloor.
\]
On the first input, the slowest worker requires 23.50\,ns/page; at $c_0=500$\,ns, that worker needs at least 50 pages per full batch in steady state, ruling out caps of 8 and 32. However, this analytical screen does not guarantee target throughput. Because Eq.~(\ref{eq:screen}) assumes uniformly spaced arrivals and neglects device contention and drain idle time, its upper bound at $c_0=0$ still admits $g=128$ even though a 128-page threshold stalls in simulation.

\subsection{Flash Latency and Parallelism}
\label{sec:limits}
\begin{figure}[t]
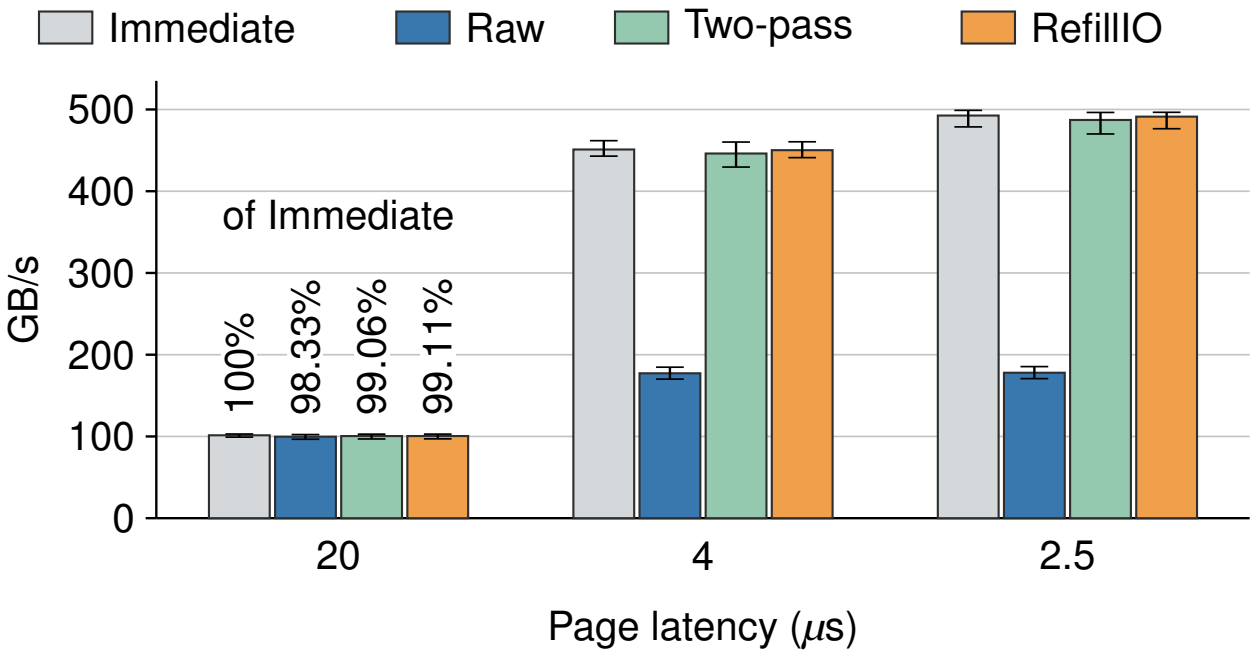

\centering\LatencyPlot
\caption{\textbf{Sensitivity to page-read latency.} Modeled bandwidth over 16,384 reads; whiskers span six inputs. Raw uses the page CQ, whereas the specialized paths receive validated page identifiers directly. All three host paths use 8-page batches. Percentages are relative to immediate refill at 20~$\mu$s, not to the media budget.}
\label{fig:latency}
\end{figure}

We isolate the effect of page-read latency in a separate set of 16,384-page simulations (Figure~\ref{fig:latency}). Hu et al. use 4 and 20~$\mu$s in an illustrative calculation and discuss an estimate near 20~$\mu$s in a later revision~\cite{huv3}; neither value calibrates our model to commercial hardware.

At 20~$\mu$s, Raw with 8-page batches sustains 99.71\,GB/s, reaching 98.33\% of the workload reference (101.40\,GB/s). At 4~$\mu$s, however, the reference rises to 451.04\,GB/s, whereas Raw sustains only 177.28\,GB/s with 8-page batches and 204.84\,GB/s with 64-page batches; RefillIO with direct completions reaches 450.20\,GB/s. Thus, the host can close the software gap and approach the workload reference even when the media cannot sustain the 486.4\,GB/s target.

\paragraph{Stream length.}
At 2.5~$\mu$s, RefillIO with direct completions achieves 491.23\,GB/s on the 16,384-page streams, and both RefillIO and immediate refill fall below the target on the same input. Our primary 32,768-page streams (\S\ref{sec:method}) extend these 16,384-page streams while retaining each port's address prefix, so the two sets are not independent.

\paragraph{Queue depth and media admission.}
\begin{figure*}[t]
\centering\SurfacePlot
\caption{\textbf{Joint sensitivity to queue depth, refill policy, and page-read latency.} Modeled GB/s through drain for one 32,768-page input; dark cells meet the 486.4\,GB/s target before rounding. Columns scale slots, packet credits, and media admissions together with fixed flash-array parallelism (16 single-plane chips per channel). Panels (a) and (b) show threshold policies (Wait for 8, Wait for 128), which charge full service time to partial batches; panel (c) shows the work-conserving cap (Take up to 128), which uses actual batch size. Per-page costs are identical across policies, with no added notification cost.}
\label{fig:surface}
\end{figure*}
By Little's law~\cite{little}, sustaining 486.4\,GB/s with 4\,KiB reads and a minimum residence time of 20~$\mu$s requires at least 2,375 slots. However, additional host buffers alone cannot increase the internal parallelism of the flash arrays.

Figure~\ref{fig:surface} evaluates 16 $(D, t_R)$ configurations using one address stream and the four per-worker costs measured at 8 pages. For $D$ slots, we allow $D/4$ media admissions per stack and $D$ packets per port (module), and the adapter allocates $\max(32,D/64)$ return-map entries per port by shortening the generation field within the 14-bit fragment ID. At 8,192 slots only one generation bit remains, so an independent check rejects tag reuse while packets carrying the previous tag remain active. We do not model the additional cache pressure of larger queues.

Even with identical per-page costs, the work-conserving policy does not always yield higher bandwidth. At 2.5~$\mu$s and 2,048 slots, a threshold of 128 achieves 491.87\,GB/s versus 483.12\,GB/s for the corresponding cap, because eliminating batch-formation wait does not eliminate device queueing or tail drain.

At 20~$\mu$s with immediate refill, raising $D$ alone from 1,024 to 4,096 increases bandwidth only from 109.46 to 109.50\,GB/s. Scaling media admission limits and packet credits alongside $D$ raises bandwidth to 124.24\,GB/s, because each channel still maps to 16 single-plane chips~\cite{slug}. Moreover, for a fixed stream length, deeper queues can increase the fraction of time spent draining; these full-stream rates are therefore not steady-state bounds.

\paragraph{Media geometry.}
To test whether host costs matter again under greater flash parallelism, we increase the number of core dies per channel from one to eight at 4,096 slots. To preserve capacity and retain four blocks per chip, we reduce the number of pages per block from 256 to 32. Changing only the number of pages per block leaves the workload reference unchanged at 124.24\,GB/s, whereas adding core dies raises it to 401.00\,GB/s. With work-conserving refill capped at 128, RefillIO achieves 402.93\,GB/s---slightly above the 401.00\,GB/s reference due to minor drain-phase scheduling differences on this single stream---while Raw reaches 196.23\,GB/s. Including two additional paired inputs yields aggregate rates of 419.03\,GB/s for RefillIO and 201.39\,GB/s for Raw. Thus, even at 20~$\mu$s, host processing becomes the bottleneck once media parallelism grows, although neither path reaches the 486.4\,GB/s target in this hypothetical geometry.

\subsection{Response Ordering and Validation}
\label{sec:order}
We next examine two forms of interleaving: page completions across ports and fragments from different pages within a port.

\paragraph{Cross-port completions.}
In the 16,384-page simulation with direct completions at 2.5~$\mu$s, only 1 of 12,288 8-page batches contains completions from a single port. To relax the single-port assumption in our primary host replay, we interleave eight ports per batch and include initialization and lookup costs for a 256-entry table per worker. On the 32,768-page streams with a page CQ, RefillIO achieves 498.69\,GB/s at 8 pages and Raw achieves 203.53\,GB/s at 64. With direct completions, Two-pass and RefillIO reach 499.16 and 500.08\,GB/s, respectively, with both meeting the target on all six inputs. In both layouts, however, the 64 fragments of each page remain contiguous.

\paragraph{Fragment interleaving.}
To test non-contiguous fragment arrivals, we interleave contiguous runs of $m$ fragments across 16 pages per port while preserving both within-page order and page completion order. On four cores with 32-page batches across 12 additional paired inputs, median RefillIO throughput for $m=1,2,4,8,16,64$ is 11.5, 21.1, 32.8, 46.1, 90.1, and 148.9 million renewals/s, respectively. Only the fully contiguous case ($m=64$) exceeds 118.75 million renewals/s: at $m=16$, each page requires four mask updates, while shorter runs fall back to scalar validation. Our primary host results therefore depend on fragment locality, and grouping fragments upstream would introduce buffering and latency costs not modeled here.

\paragraph{Host versus controller validation.}
On eight cores with 128-page batches, replacing host fragment validation with prevalidated page IDs increases Raw's replay rate from 103.01 to 132.53 million renewals/s. Raw meets the 118.75 million renewals/s CPU target on all six paired inputs, but on only four when both runs of each pair must pass individually. This comparison excludes the controller cost of producing validated page IDs.

\begin{figure*}[t]
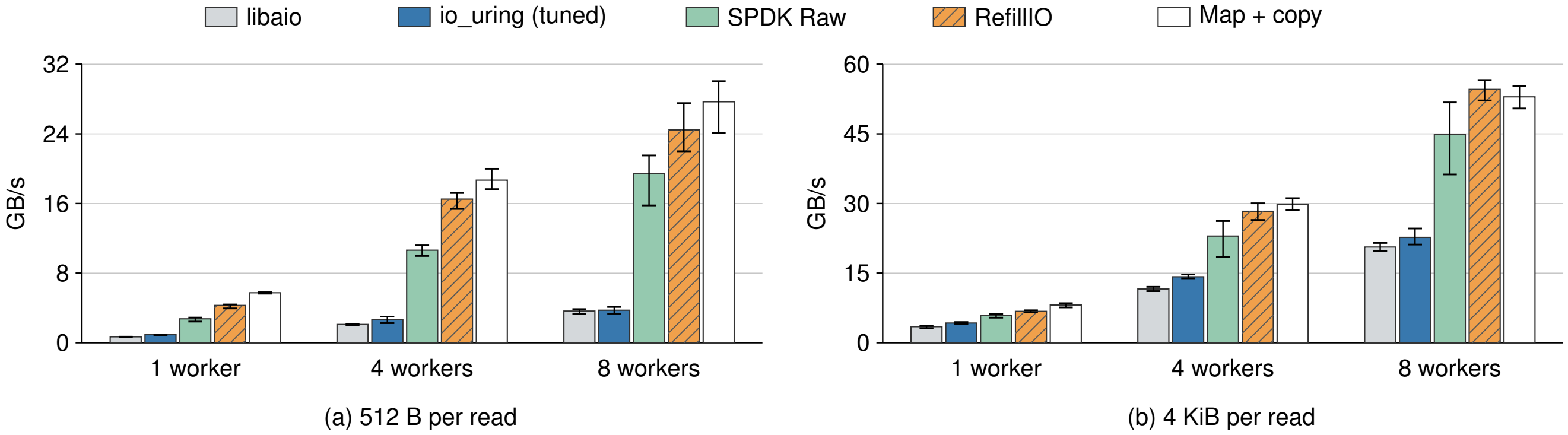

\centering\MeasuredPlot
\caption{\textbf{Measured read bandwidth through consumption across 1, 4, and 8 workers.} With eight workers, as read size increases from 512\,B to 4\,KiB, the RefillIO/io\_uring throughput ratio decreases from $6.54\times$ to $2.40\times$, while the absolute difference increases from 20.71 to 31.87\,GB/s. Each path uses its training configuration. Bars aggregate both runs of six inputs; whiskers span individual input rates. Vertical scales differ.}
\label{fig:delivery}
\end{figure*}

\subsection{In-Memory Read Performance}
\label{sec:delivery}
We next measure memory-backed reads through consumption of the final byte (Figure~\ref{fig:delivery}). Linux file reads enter the kernel, whereas userspace paths copy from a memory mapping; neither path accesses flash or validates HBF fragments.

\paragraph{Workload.}
We pin 1, 4, or 8 workers to separate physical cores. Each worker reads a private, prefaulted 64\,MiB file created with \texttt{memfd\_create}, visiting 16,384 pages twice in independently shuffled orders and reading either a full 4\,KiB page or its first 512\,B. Before releasing each buffer, the worker reduces every returned word with AVX2. Paired paths share the address sequence but may complete reads in different orders.

\paragraph{Linux paths.}
On Linux 5.15 with libaio 0.3.112 and liburing 2.1, we evaluate \texttt{pread}, libaio, and four io\_uring modes: ordinary reads, file registration alone, and two fixed-buffer configurations with a registered file (either one contiguous pool or one entry per slot). No configuration reserves a submission polling core, and reported worker counts exclude kernel processing on other cores.

Both asynchronous APIs retrieve up to $B$ completions, waiting for one only if none are ready~\cite{linuxapis}. We allow either one batch or a full window outstanding out of 1,024 buffers in total ($1{,}024/C$ per worker). Buffered libaio submissions on \texttt{memfd} may execute synchronously. We use default ring flags and exclude direct I/O, device polling, single-issuer and deferred-task modes, and NVMe passthrough.

\paragraph{Userspace paths.}
An in-thread software responder (copy peer) running on the same core copies each window and posts shuffled completions. For RefillIO, Fixed slot, and Two-pass, the responder verifies the operation, length, address bounds, and buffer binding before copying from the submitted address. For Raw, the responder uses the known address schedule rather than reading back Raw's non-temporal SQ stores on the same core, avoiding a store-forwarding dependency absent on a physical device. We audit Raw's commands outside the timed interval. The Map + copy baseline copies directly from the memory mapping and bypasses queue management.

\paragraph{Selection and checks.}
For each read size and core count, we choose $B\in\{8,32,64,128\}$ (as well as the Linux window depth and io\_uring mode) by minimizing total time on three training inputs. Timing excludes allocation, prefaulting, registration, and 4,096 warmup reads per worker. On six held-out inputs, we run the paths in randomized order and its reverse. We verify every byte on a separate audit input across all 338 tested configurations, and check address order and reduction checksums for every timed worker.

\begin{table}[t]
\centering
\caption{\textbf{Measured read bandwidth with eight workers.} $B/D_w$ denotes the batch cap and per-worker window depth. The first io\_uring row uses no registration; pool and slots denote alternative buffer registrations with a registered file. Bold marks the io\_uring configuration selected on training inputs, not necessarily the test-set maximum.}
\label{tab:ram}
\small\setlength{\tabcolsep}{3pt}
\begin{tabular*}{\columnwidth}{@{\extracolsep{\fill}}lrrrr@{}}\toprule
 & \multicolumn{2}{c}{512\,B} & \multicolumn{2}{c}{4\,KiB}\\
\cmidrule(lr){2-3}\cmidrule(l){4-5}
Path & $B/D_w$ & GB/s & $B/D_w$ & GB/s\\\midrule
\DeliveryRows\bottomrule
\end{tabular*}
\end{table}

\paragraph{Read throughput.}
Table~\ref{tab:ram} reports 4\,KiB read bandwidths of 54.57, 44.92, and 52.62\,GB/s for RefillIO, Raw, and Fixed slot on eight cores. Raw alone achieves $1.98\times$ the bandwidth of tuned io\_uring (22.71\,GB/s), while RefillIO achieves $2.40\times$ io\_uring and $2.65\times$ libaio (20.62\,GB/s); buffered libaio also trails synchronous \texttt{pread} (21.65\,GB/s). Because these cross-interface ratios reflect differences in the copy path as well as queueing, comparing against Fixed slot on the identical copy path isolates a 3.7\% gain. In Table~\ref{tab:ram}, Two-pass drops to 45.61\,GB/s due to slow reverse runs on the original six inputs (min 27.30\,GB/s), as examined further below.

For 512\,B reads, training selects file registration alone (3.74\,GB/s), where RefillIO achieves 24.45\,GB/s ($6.54\times$, Figure~\ref{fig:delivery}(a)). Because ordinary reads yield the highest io\_uring test rate (3.93\,GB/s), the ratio against the best test-set io\_uring mode drops to $6.22\times$. RefillIO processes 47.76 million reads/s, or $6.72\times$ the libaio rate. Again, these ratios characterize memory-backed reads rather than flash performance.

\begin{figure}[t]
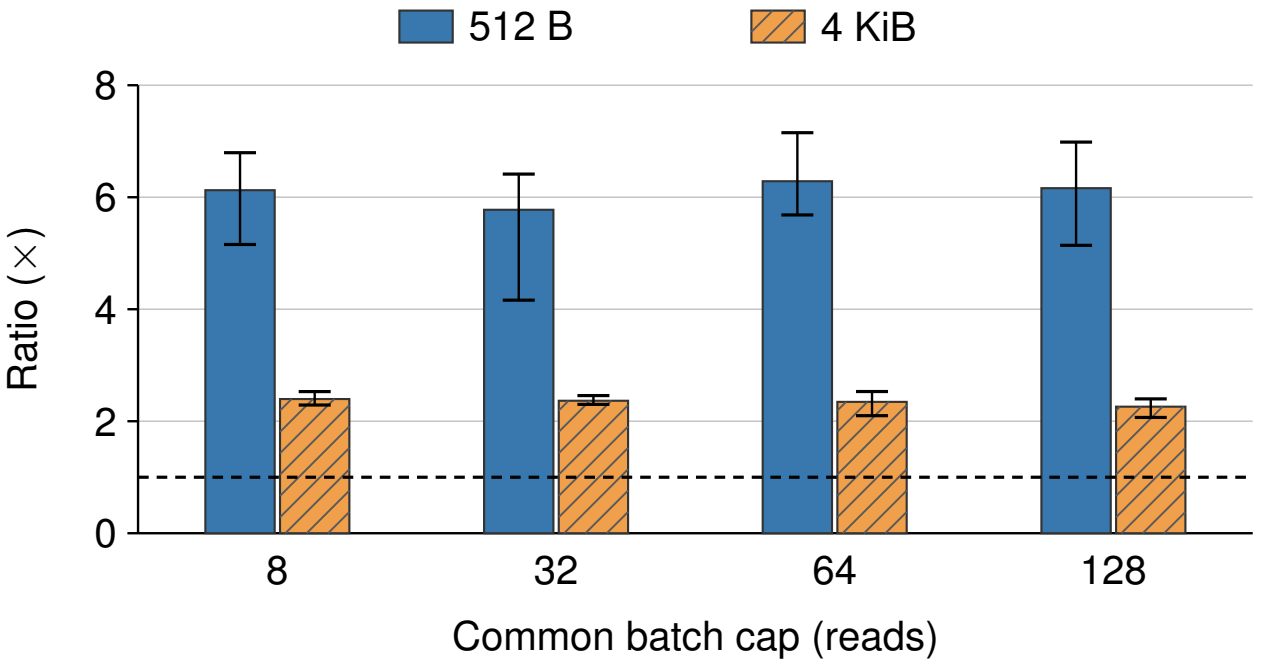

\centering\EqualPlot
\caption{\textbf{Throughput at matched batch caps.} Bars show the measured RefillIO/io\_uring throughput ratio with eight workers and 128 slots per worker. For each cap, we select the fastest io\_uring configuration per input before aggregating elapsed times. Whiskers span the ratios across six additional inputs; the dashed line denotes parity.}
\label{fig:equal}
\end{figure}

\paragraph{Matched windows and batch caps.}
On six additional inputs, we fix the window at 128 reads per worker and evaluate all four caps, selecting the fastest io\_uring mode in hindsight per input and cap (using the same mode for both runs). Under this matched-window test, the RefillIO/io\_uring ratio ranges from $2.26\times$ to $2.40\times$ for 4\,KiB reads and from $5.78\times$ to $6.29\times$ for 512\,B reads (Figure~\ref{fig:equal}).

We also select the best cap for each Linux path per input in hindsight while fixing RefillIO's cap at 8. Relative to io\_uring, RefillIO still achieves $2.32\times$ for 4\,KiB reads (54.46 versus 23.49\,GB/s) and $5.87\times$ for 512\,B reads; the corresponding ratios against libaio are $2.60\times$ and $6.74\times$. These retrospective choices favor Linux within the tested configurations but do not bound performance on newer kernels or real block devices.

\paragraph{Matched copy paths.}
Comparing on identical copy paths across these six additional inputs, Two-pass at its training-selected cap of 128 reaches 54.51\,GB/s for 4\,KiB reads versus 54.46\,GB/s for RefillIO at 8. The two perform similarly, each winning on three of the six inputs. Selecting caps per input in hindsight yields 55.38\,GB/s for Two-pass and 55.79\,GB/s for RefillIO. For 512\,B reads in Table~\ref{tab:ram}, both specialized baselines outperform RefillIO, and Map + copy outperforms all three.

\paragraph{Copy and consumption order.}
Surprisingly, RefillIO exceeds bare Map + copy (52.97\,GB/s) on all six original 4\,KiB inputs in Table~\ref{tab:ram} despite queue overhead. One difference is scheduling: userspace queue paths copy a window before consumption, whereas the original Map + copy loop consumes each page immediately. Across 12 additional paired inputs with unchanged binaries, RefillIO wins only 7 of 12 pairs, with aggregate rates of 54.18 versus 53.69\,GB/s and medians of 54.02 versus 54.30\,GB/s. Varying only the batch of copies before reduction in a standalone mapped-copy binary yields 52.89, 55.36, and 56.59\,GB/s for 1, 8, and 128 pages, respectively. Thus, copy-consumption scheduling can reverse the ranking, though without hardware counters we cannot attribute this to caching or prefetching.

\section{Discussion}
\label{sec:discussion}
\paragraph{Buffer lifetime and recovery.}
An asynchronous GPU gather may retain a buffer after HBF completion; safe reuse then requires both completion processing and release of a lease identifying the slot and generation. If $u_j$ denotes consumer release and $r_j$ the earliest reuse time otherwise, the additional occupancy is $U_j=\max(0,u_j-r_j)$, adding $\overline U$ to the left-hand side of Eq.~(\ref{eq:budget}) with induced batch queueing already accounted for in $H$. Because a timeout alone cannot authorize reuse, in-flight transfers must quiesce before slot recovery or generation wraparound. Our prototype implements neither asynchronous leases nor recovery.

\paragraph{Shared queues and doorbells.}
With shared queues, per-owner reservations prevent one tenant from exhausting credits but may leave reserved slots idle. Physical hardware doorbells also incur ordering and transport costs, whereas Table~\ref{tab:eager} models only the serialized CPU component. Together, our results motivate decoupling the poll limit from the refill threshold, but establish neither a universal cap nor an online adaptation policy.

\section{Related Work}
\paragraph{Batching and concurrency.}
Little's law relates mean concurrency to throughput and mean residence time~\cite{little}. In networking, IX processes bounded batches without waiting for them to fill and coalesces receive-ring replenishment~\cite{ix}, while Linux NAPI similarly bounds receive work per poll~\cite{napi}. Our work studies how bounded batching interacts with the CPU cost of validating 64 fragments per page and the slot time each page occupies a buffer.

\paragraph{Storage software.}
OrchFS increases write concurrency by changing how file systems translate application requests into device I/O~\cite{orchfs}; RefillIO instead preserves the sequence of independent reads per port and changes when the host replenishes them. SPDK already indexes trackers by CID and batches doorbell notifications~\cite{spdk,walker}, whereas RefillIO binds each CID to a destination buffer for the queue lifetime. Unlike grouped addressing in LightNVM and Open-Channel SSDs~\cite{lightnvm,ocssd}, RefillIO retains one command and status per page.

\paragraph{I/O control placement.}
I/O Passthru embeds a device command inside an io\_uring submission, whereas XRP issues dependent reads directly from the NVMe completion path~\cite{passthru,xrp}; our memory-backed file baseline exercises neither mechanism. BaM and GeminiFS enable GPU-initiated storage access~\cite{bam,geminifs}, uGDS manages NVMe queues in userspace for GPU transfers~\cite{ugds}, and SODE executes data-dependent reads on the device~\cite{sode}. By contrast, RefillIO targets independent reads with CPU-side control and immediate consumption.

\paragraph{HBF modeling.}
HBFWeave coordinates DRAM caching and flash scheduling for sparse LLM inference~\cite{weave}, while HBF-EventLab holds a channel credit until the response reaches the host~\cite{eventlab}. Zhang et al. show that limiting outstanding requests can reduce simulated HBF bandwidth~\cite{hbfdes}. We study a complementary limit: after a response arrives, the host can still retain its buffer and delay the next read. We combine measured host costs with SlugLab HBFSim~\cite{huv3,slug}, distinct from HBF-Sim~\cite{hbfsim}.

\section{Conclusion}
High completion-processing throughput on the host does not guarantee sufficient read concurrency on high-bandwidth flash. RefillIO cuts per-read host overhead by binding command identifiers (CIDs) to registered buffers for the queue lifetime, while our slot-time budget separates CPU service limits from post-completion buffer retention. Together, our measurements and closed-loop simulations explain why waiting for 128 completions degrades concurrency whereas capping work-conserving polls at 128 does not, and why simpler fixed-slot paths also meet the target when replacements are issued promptly. Ultimately, host optimizations translate into sustained bandwidth only when flash parallelism can absorb the concurrency and page fragments arrive with locality. Future HBF host interfaces should therefore decouple poll limits from refill thresholds, bound buffer residence across asynchronous consumers, and avoid fragment interleaving that defeats vectorized validation.

\begingroup\raggedright
\endgroup
\end{document}